\documentclass[aps,prd,reprint,floatfix,nofootinbib,amsmath,amssymb]{revtex4-2}

\usepackage[T1]{fontenc}
\usepackage{bm}
\usepackage{booktabs}
\usepackage{graphicx}
\usepackage{mathrsfs}
\usepackage[hidelinks]{hyperref}
\usepackage{orcidlink}

\newcommand{\dd}{\mathrm{d}}
\newcommand{\ii}{\mathrm{i}}
\newcommand{\scri}{\mathscr{I}}

\newcommand{\ratio}{R}
\newcommand{\Th}{\text{\TH}}

\begin{document}
\raggedbottom

\title{Nonlinear Quasinormal Modes of Kerr Black Holes}

\author{Neev Khera \orcidlink{0000-0003-3515-2859}}
\email{nkhera@tsinghua.edu.cn}
\affiliation{Department of Astronomy, Tsinghua University, Beijing 100084, China}
\author{Huan Yang \orcidlink{0000-0002-9965-3030}}
\email{hyangdoa@tsinghua.edu.cn}
\affiliation{Department of Astronomy, Tsinghua University, Beijing 100084, China}

\begin{abstract}
Nonlinear effects of a black hole ringdown become important as ringdown models are extended towards
the merger.  We develop a perturbative
framework for computing nonlinear quasinormal-mode amplitudes of Kerr black holes. The framework predicts each driven nonlinear quasinormal mode
amplitude from first principles as a product of the parent linear mode amplitudes
and coupling coefficients determined by the mass and spin of the remnant black hole. We apply this framework to third order to compute modes
that include the backreaction of the changing mass and spin of the remnant black hole onto the gravitational radiation.
\end{abstract}

\maketitle

\section{Introduction}
\label{sec:introduction}
The ringdown of a binary black-hole merger offers a way to measure the
properties of the remnant, learn how it formed, and test gravity in the
strong-field regime. We can describe the evolution of the spacetime in the ringdown regime by
perturbation theory around the remnant. The ringdown waveform contains quasinormal modes
(QNMs)~\cite{Teukolsky1973,Leaver1985,BertiCardosoWill2006}, damped oscillations at frequencies characteristic of the remnant.
For a Kerr black hole, their frequencies and damping times are set by the
remnant mass and spin, while their excitation amplitudes depend on the
progenitor binary and the merger
dynamics~\cite{Hughes:2019zmt,Cheung:2023vki,KamaretsosHannamSathyaprakash2012,SuEtAl2026Kerr}.
Resolving several modes also allows us to test whether their frequencies and damping times are consistent with a single Kerr
black hole, testing general relativity (GR) directly in the strong field regime~\cite{Berti:2018vdi,Berti:2025hly,LVK2026Spectroscopy}.

Starting a linear QNM ringdown analysis closer to merger gives access to more of the
signal, but this creates increasing systematic bias. Even at linear order, the waveform includes direct
radiation and tails in addition to QNMs, and the evolving source can
continue to excite the early
response~\cite{Leaver1986,Andersson1997,Price1972I,Price1972II,GundlachPricePullin1994,ChingEtAl1995,Barack2000,DeAmicisEtAl2025,SuEtAl2026Schwarzschild,SuEtAl2026Kerr}.
Furthermore, these components can all enter nonlinear interactions, which become increasingly important at early times. Unlike freely oscillating QNMs, modelling the direct waves 
and driven QNM contributions requires a model of the source history. Thus, a complete early ringdown model must incorporate all these effects and their nonlinear interactions. Nonetheless, freely ringing QNMs provide a tractable starting point because of the simplicity of the models, and can provide substantial improvements over a linear only QNM model.

The amplitudes and phases of these nonlinear modes probe the gravitational
self-interactions predicted by Einstein's
equations~\cite{LagosHui2023,MaYang2024,KheraMaYang2025}. At second order,
the coupling of two linear modes produces quadratic QNMs, which have been
identified in numerical-relativity simulations of
binary black-hole mergers~\cite{MitmanEtAl2023,CheungEtAl2023,Cheung:2023vki}
and in the dynamics of the remnant horizon~\cite{Khera:2023oyf}. Time-domain
calculations of second-order Kerr perturbations provide a complementary route
to the nonlinear response~\cite{Ripley:2020xby}. Perturbative calculations
have determined quadratic coupling coefficients in
Schwarzschild~\cite{NakanoIoka2007,Bucciotti:2024zyp,Bucciotti:2024jrv,Bourg:2024jme}
and in Kerr~\cite{MaYang2024,KheraMaYang2025}. Furthermore, there is evidence of these modes being detected in GW250114~\cite{Wang:2026rev}.

Going beyond second order is increasingly important at earlier times. At third order, the response includes the backreaction of the mass and spin
changes induced by absorption at the
horizon~\cite{Sberna:2021eui,Zhu:2024dyl,May:2024rrg}. In the large-$D$ limit,
Emparan et al.~\cite{EmparanEtAl2026LargeD} derived the cubic response of a static
black-hole horizon driven by a single QNM. The cubic self-coupling
of the fundamental $(2,2)$ mode has been computed perturbatively~\cite{ChenXie2026Schwarzschild,Zhang2026OddOrder} and identified in the $(6,6)$ strain
multipole of numerical-relativity waveforms~\cite{Dyer:2025hdt,Zhang2026OddOrder}. Cubic couplings can also
feed the dominant $(2,2)$ strain multipole at frequencies close to those of
linear overtones. Therefore, third order effects can be crucial to remove biases in the linear amplitude fits. Fits using only linear modes can then attribute part of
the cubic signal to the overtones and bias their inferred excitation
amplitudes~\cite{KheraYangLetter2026}.

To distinguish these contributions, and compute other nonlinear modes, we develop the framework to compute the nonlinear QNM amplitudes from
their linear parent modes using nonlinear perturbation theory. We formulate the perturbation equations as a
hierarchy in which the reconstructed lower-order metrics source the next
order~\cite{Campanelli:1998jv}. The calculation uses complementary light-cone gauges near future
null infinity and the event horizon and imposes outgoing conditions on
complex radial contours, with a separate prescription for purely imaginary
frequencies.

We apply this framework to cubic modes that include mass and spin backreaction. We test the reconstructed second- and third-order metrics by evaluating their vacuum Ricci residuals. In the companion Letter~\cite{KheraYangLetter2026}, we use
these predictions to identify an appreciable cubic contribution to the
dominant strain multipole in a numerical-relativity waveform during early
ringdown.

We use metric signature $(-,+,+,+)$ and units $G=c=1$. We use the Geroch-Held-Penrose formalism and notation~\cite{GerochHeldPenrose1973} throughout, with the principal null directions of Kerr as the null frame.

\section{Perturbations of Kerr}
\label{sec:procedure}

To compute nonlinearities in perturbation theory, we expand the metric about the
Kerr spacetime $g^{\circ}_{ab}$ of the final remnant,
\begin{equation}
 g_{ab}=g^{\circ}_{ab}+\sum_{k\geq1}\epsilon^k h^{(k)}_{ab},
 \label{eq:metric-expansion}
\end{equation}
where $\epsilon$ tracks perturbative order and $h^{(k)}_{ab}$ is the metric
perturbation at order $k$.

Consider first the linear theory driven by a matter source $T_{ab}$. The linearized Einstein's equations are
\begin{equation}
G^{(1)}_{ab}[h^{(1)}]=8\pi T_{ab}\,,
\end{equation}
where $G^{(1)}$ is the linear variation of the Einstein tensor for the Kerr background.
Operator identities of the Kerr background decouple the linearized Weyl scalars
$\Psi_0^{(1)}$ and $\Psi_4^{(1)}$ from the linearized Einstein
equations~\cite{Wald1978,Pound:2021qin}. The resulting Teukolsky equations
separate into radial and angular parts~\cite{Teukolsky1973} and take
the form
\begin{align}
 \mathcal O\Psi_0^{(1)}&=8\pi\mathcal S_0[T],\qquad
 \mathcal O'\Psi_4^{(1)}=8\pi\mathcal S_4[T].
\end{align}
Here $\mathcal O$ and $\mathcal O'$ are the spin-$+2$ and spin-$-2$
Teukolsky operators, respectively. In GHP notation they are~\cite{Pound:2021qin}
\begin{align}
 \mathcal O={}&(\Th-4\rho-\bar\rho)(\Th'-\rho')\nonumber\\
 &-(\eth-4\tau-\bar\tau')(\eth'-\tau')-3\Psi_2^{(0)},\\
 \mathcal O'={}&(\Th'-4\rho'-\bar\rho')(\Th-\rho)\nonumber\\
 &-(\eth'-4\tau'-\bar\tau)(\eth-\tau)-3\Psi_2^{(0)}.
\end{align}
The spin coefficients and $\Psi_2^{(0)}$ are evaluated on Kerr, and
each GHP derivative acts with the weights of its operand.

The source operators $\mathcal S_0$ and $\mathcal S_4$ act on tetrad
projections of the stress-energy tensor. For spin $-2$ we have
\begin{align}
  \label{eq:S4-eqn}
 &\mathcal S_4[T]=\tfrac12(\eth'-\bar\tau-4\tau')
 \bigl[(\Th'-2\bar\rho')T_{n\bar m}
       -(\eth'-\bar\tau)T_{nn}\bigr]\nonumber\\
 &\quad+\tfrac12(\Th'-4\rho'-\bar\rho')
 \bigl[(\eth'-2\bar\tau)T_{n\bar m}
       -(\Th'-\bar\rho')T_{\bar m\bar m}\bigr]\,,
\end{align}
where the subscripts denote projections on the background principal tetrad,
for example $T_{n\bar m}=T_{ab}n^a\bar m^b$. The operator
$\mathcal S_0$ follows by GHP priming the above equation, which interchanges $\ell^a$
with $n^a$ and $m^a$ with $\bar m^a$.

The operators $\mathcal T_0$ and $\mathcal T_4$ extract the linearized
Weyl scalars from the metric perturbation,
$\Psi_0^{(1)}=\mathcal T_0[h^{(1)}]$ and
$\Psi_4^{(1)}=\mathcal T_4[h^{(1)}]$. Using the same tetrad projection
convention for $h_{ab}$, we have
\begin{align}
 \mathcal T_4[h]={}&-\tfrac12\bigl[
 (\eth'-\bar\tau)^2 h_{nn}
 +(\Th'-\bar\rho')^2 h_{\bar m\bar m}\nonumber\\
 &\quad-\bigl((\Th'-\bar\rho')(\eth'-2\bar\tau)\nonumber\\
 &\qquad\quad+(\eth'-\bar\tau)(\Th'-2\bar\rho')\bigr)h_{n\bar m}
 \bigr].
\end{align}
The operator $\mathcal T_0$ follows by GHP priming. Writing
$(\mathcal E h)_{ab}=G^{(1)}_{ab}[h]$ for the linearized Einstein
operator, the identities underlying the decoupling are
\begin{equation}
 \mathcal S_0\mathcal E=\mathcal O\mathcal T_0,\qquad
 \mathcal S_4\mathcal E=\mathcal O'\mathcal T_4\,,
 \label{eq:teukolsky-operator-identities}
\end{equation}
which convert the linearized Einstein equations into the Teukolsky equations.

Beyond linear order, consider the source free case where the nonlinear terms in Einstein's equations drive
the higher-order metric even in vacuum. At order $k$, every term
containing two or more perturbations
involves only orders below $k$, which can be moved to the right-hand side
to define an effective stress-energy tensor,
\begin{align}
 G^{(1)}_{ab}[h^{(k)}]
 &=-\sum_{n=2}^{k}\frac1{n!}
 \sum_{\substack{k_1+\cdots+k_n=k\\ k_i\geq1}}
 G^{(n)}_{ab}[h^{(k_1)},\ldots,h^{(k_n)}]\nonumber\\
 &=8\pi T_{ab}^{(k),\mathrm{eff}}.
 \label{eq:order-k-source}
\end{align}
Here $G^{(n)}_{ab}$ is the $n$th variation of the Einstein tensor about Kerr,
evaluated on the indicated metric perturbations. The order-$k$ metric thus satisfies the same sourced linearized Einstein
equation, with $T_{ab}$ replaced by $T_{ab}^{(k),\mathrm{eff}}$. Thus applying the same operators in~\eqref{eq:teukolsky-operator-identities} gives us a separated Teukolsky equation for the \emph{reduced} Weyl scalars
$\Psi_0^{(k)}=\mathcal T_0[h^{(k)}]$ and
$\Psi_4^{(k)}=\mathcal T_4[h^{(k)}]$~\cite{Spiers:2023cip}. These are distinct from the order-$k$ Weyl scalars, which contain nonlinear terms in the lower-order metric components.
The reduced fields thus satisfy
\begin{align}
 \mathcal O'\Psi_4^{(k)}&=8\pi S_4^{(k)},\qquad
 \mathcal O\Psi_0^{(k)}=8\pi S_0^{(k)}.\label{eq:teukolsky-eq}
\end{align}
Here $S_i^{(k)}=\mathcal S_i[T^{(k),\mathrm{eff}}]$ for $i=0,4$.

The leading coefficient of $\Psi_4^{(k)}$ determines the radiation at
future null infinity---the nonlinear terms that differ between the reduced and full Weyl scalars decay faster than $1/r$ and thus do not contribute to the radiative fields~\cite{Spiers:2023cip}. To continue to order $k+1$, however, we need
$h^{(k)}_{ab}$ itself in the source of Eq.~\eqref{eq:order-k-source}.
We recover this metric by using $\Psi_0^{(k)}$ and $\Psi_4^{(k)}$ as
curvature data for the reconstruction. Since both fields must describe
the same metric, their relative normalization at vacuum order is fixed
by the Teukolsky--Starobinsky identities~\cite{Pound:2021qin}. At sourced orders, the two
equations use projections of the same effective stress-energy tensor
and compatible boundary and gauge-matching conditions.

\subsection{Metric reconstruction}
\label{sec:reconstruction}

At order $k$, we use the reduced Weyl scalars $\Psi_0^{(k)}$ and
$\Psi_4^{(k)}$ as curvature data for reconstructing $h_{ab}^{(k)}$.
By Eq.~\eqref{eq:order-k-source}, the reconstruction has the same form
as in sourced linear theory, with the effective stress-energy tensor
$T_{ab}^{(k),\mathrm{eff}}$ in place of the matter stress-energy tensor.
Trace reversal of $8\pi T_{ab}^{(k),\mathrm{eff}}$ gives the linearized
Ricci tensor, from which we compute the Newman--Penrose sources
$\Phi_{ij}$ and $\Lambda$.

Since the reconstruction equations are linear in the perturbations and
have the same form at every order, we suppress the superscript $(k)$ on
the perturbations and sources below. We write $\Psi_2^{(0)}$ for the
background Kerr Weyl scalar and $\Psi_2$ for its perturbation at the
order being reconstructed.

We use the gauge freedom of $h_{ab}$ to write the reconstruction as
transport along the principal null directions. The outgoing light-cone
gauge (OLG) is well suited to the region near null infinity, where its
defining congruence is free of caustics and the resulting transport equations are not singular. Because the congruence 
can develop caustics near the horizon, we switch at $r=r_c$ to the ingoing light-cone gauge
(ILG)~\cite{Preston:2006ze}. With $\ell^a$ and $n^a$ the outgoing and
ingoing principal null directions, respectively, the conditions in the
two domains are
\begin{equation}
 h_{ab}^{\mathrm{in}}n^b=0\quad(r<r_c),\qquad
 h_{ab}^{\mathrm{out}}\ell^b=0\quad(r>r_c).
\end{equation}
We integrate inward from null infinity in the OLG and use the metric
transformed at $r_c$ to initialize transport in the ILG.

\subsubsection{Outgoing reconstruction}

The OLG removes all projections of $h_{ab}$ along $\ell^a$. The metric perturbation is therefore of the form
\begin{align}
 h_{ab}={}&h_{mm}\bar m_a\bar m_b+h_{\bar m\bar m}m_am_b
 +2h_{m\bar m}m_{(a}\bar m_{b)}\nonumber\\
 &-2h_{nm}\ell_{(a}\bar m_{b)}
 -2h_{n\bar m}\ell_{(a}m_{b)}+h_{nn}\ell_a\ell_b .
\end{align}
To obtain these components, we use the linearized Newman--Penrose
equations to relate their derivatives along $\ell^a$ to curvature and
perturbations of the null
tetrad~\cite{NewmanPenrose1962,GerochHeldPenrose1973,Chrzanowski1975,Wald1978,Green:2019nam,Spiers:2023cip,Loutrel:2020wbw}.
We denote the perturbation of the outgoing shear by $\sigma$ and the
perturbations of the spin coefficients $\rho$ and $\tau$ by $\delta\rho$
and $\delta\tau$, respectively.

Each first-order transport equation leaves a homogeneous solution whose
coefficient must be fixed. To see which coefficients can be set by
asymptotic flatness, consider a transport equation of the form
\begin{equation*}
 (\Th-n_1\rho-n_2\bar\rho)X=S.
\end{equation*}
The homogeneous solution is $F\rho^{n_1}\bar\rho^{n_2}$, where
$\ell^a\nabla_a F=0$. Thus $F$ is constant along each outgoing ray.
If the homogeneous solution is nonzero on that ray, $F$ has a nonzero
limit at null infinity. Since $\rho\sim-1/r$ there, the homogeneous
solution falls as $r^{-(n_1+n_2)}$.
If asymptotic flatness dictates that the field $X$ must decay faster than $r^{-(n_1+n_2)}$, the boundary conditions can be set directly by imposing the required decay rate of the field---the homogeneous solution cannot be added and thus the solution is uniquely determined. Otherwise, boundary data or residual gauge freedom are needed to pick the particular solution. 

We begin with the trace-free component of the angular metric $h_{mm}$. This metric component can be reconstructed from the spin coefficient $\sigma$, whose transport equation is driven by $\Psi_0$,
\begin{align}
(\Th-\rho-\bar\rho)\sigma&=\Psi_0,\\
 (\Th+\rho-\bar\rho)h_{mm}&=-2\sigma.
\end{align}
The shear is $O(r^{-2})$, so its homogeneous coefficient requires boundary
data. Requiring $h_{mm}=O(r^{-1})$ eliminates its constant homogeneous
term.

To recover the angular trace $h_{m\bar m}$, we first integrate the
equation for the expansion perturbation $\delta\rho$, driven by the
effective Ricci projection $\Phi_{00}$,
\begin{align}
(\Th-2\rho)\delta\rho&=\Phi_{00},\\
 (\Th+\rho-\bar\rho)h_{m\bar m}&=-2\delta\rho,\\
 \delta\bar\rho&=\delta\rho+h_{m\bar m}(\rho-\bar\rho).
\end{align}
We fix the residual gauge freedom of the OLG by setting the $r^{-2}$ coefficient of
$\delta\rho$ to zero~\cite{Price:2006ke}. Requiring $h_{m\bar m}$ to decay as $\sim r^{-3}$
eliminates its homogeneous term. 

With the angular metric in
hand, next we reconstruct the mixed component $h_{nm}$. We obtain $h_{nm}$ from $\delta\tau$, which in turn is reconstructed from $\Psi_1$.
To obtain $\Psi_1$ from $\Psi_0$ we use the Bianchi identity
\begin{align}
  (\Th-4\rho)\Psi_1&=(\eth'-\tau')\Psi_0\nonumber\\
 &\quad+(\Th-2\bar\rho)\Phi_{01}
 -(\eth-\bar\tau')\Phi_{00}.\label{eq:psi1-bianchi-transport}
\end{align}
Boundary data at null infinity fix the $r^{-4}$ term in $\Psi_1$. Note that for $\Psi_1$ to satisfy peeling and decay as $r^{-4}$ the right hand side of~\eqref{eq:psi1-bianchi-transport} must decay as $r^{-6}$. But the terms involving $\Phi_{01}$ and $\Phi_{00}$ each decay
at $r^{-5}$ and cancel at leading order. Numerically, this cancellation can lead to large errors in the residual $r^{-6}$ components. Therefore, we use an alternate method to compute the combination of these 
source terms, outlined in Appendix~\ref{app:bianchi-sources}, that is manifestly $r^{-6}$ without any leading order cancellations. From $\Psi_1$ we get $\delta_\tau$ and $h_{nm}$ using the equations
\begin{align}
 \Th\delta\tau&=\Psi_1+\Phi_{01}+(\tau-\bar\tau')\delta\rho\nonumber\\
 &\quad+(\bar\tau-\tau')\sigma
 +\tfrac12\rho h_{mm}(\bar\tau-\tau')\nonumber\\
 &\quad+\tfrac12h_{m\bar m}(\tau\bar\rho-\rho\bar\tau'),\\
 (\Th-\bar\rho)h_{nm}&=-2\delta\tau-h_{mm}\tau'
 -h_{m\bar m}\bar\tau'.
\end{align}
The $r^{0}$ homogeneous term of $\delta\tau$ is killed by asymptotic flatness and the
$r^{-1}$ term in $h_{nm}$ requires boundary conditions from null infinity
 
To reconstruct the remaining metric component $h_{nn}$, we first obtain
$\Psi_2$ from the next Bianchi identity, using the previously determined
$\Psi_1$ and $\delta\rho$,
\begin{align}
(\Th-3\rho)\Psi_2&=(\eth'-2\tau')\Psi_1
 +3\delta\rho\Psi_2^{(0)}\nonumber\\
 &\quad-(\Th'-\bar\rho')\Phi_{00}
 +(\eth'-2\bar\tau)\Phi_{01}\nonumber\\
 &\quad-2\Th\Lambda-2\tau\Phi_{10}+2\rho\Phi_{11}.
 \label{eq:psi2-bianchi-transport}
\end{align}
Boundary data is also needed to fix the $r^{-3}$ coefficient of $\Psi_2$. Similar to Eq.~\eqref{eq:psi1-bianchi-transport}, the 
source terms here exhibit cancellations and are thus evaluated using the alternate methods in Appendix~\ref{app:bianchi-sources}.
The final equation determines $h_{nn}$,
\begin{align}
-\tfrac12\Th^2h_{nn}={}&\Psi_2+\bar\Psi_2+2\Phi_{11}-2\Lambda\nonumber\\
 &-(\bar\tau-2\tau')(\Th+\rho)h_{nm}\nonumber\\
 &-(\tau-2\bar\tau')(\Th+\bar\rho)h_{n\bar m}\nonumber\\
 &-h_{nm}\bar\rho(\bar\tau+\tau')
 -h_{n\bar m}\rho(\tau+\bar\tau')\nonumber\\
 &-h_{mm}(-\bar\tau^2+\bar\tau\tau'-\tau'^2)\nonumber\\
 &-h_{\bar m\bar m}(-\tau^2+\tau\bar\tau'-\bar\tau'^2)\nonumber\\
 &-h_{m\bar m}\bigl[\tau(-2\bar\tau+\tau')
 +(\bar\tau-2\tau')\bar\tau'\bigr].
\end{align}
Requiring $h_{nn}$ to decay  at null infinity excludes its constant and growing homogeneous
solutions. The barred partner equations follow by exchanging barred and
unbarred quantities at fixed Fourier labels. On a complex radial contour
we transport the barred fields on the same contour as the other fields in
the system.

\subsubsection{Boundary data at null infinity}
\label{sec:boundary-data-at-infinity}

The outgoing transport system needs boundary data for the homogeneous
parts of $\sigma$, $\Psi_1$, $\Psi_2$, and $h_{nm}$. At null infinity,
the Newman--Penrose equations relate these data to $\Psi_4$ and the
Ricci sources at the perturbative order being reconstructed. We write
$X^\circ$ for the coefficient of the leading power of $R=1/r$ in $X$.
In particular, $\Phi_{22}^\circ$ is the coefficient of $R^2$ in
$\Phi_{22}$, $\Phi_{12}^\circ$ and $\Lambda^\circ$ are the coefficients
of $R^3$ in $\Phi_{12}$ and $\Lambda$, and $\Phi_{01}^\circ$ is the
coefficient of $R^4$ in $\Phi_{01}$.

With $\eth^\circ$ and $\eth'{}^\circ$ denoting the leading angular
operators, the outgoing curvature fixes the shear at nonzero frequency
$\omega$. The shear then determines $h_{nm}^\circ$ and $\Psi_3^\circ$,
and the asymptotic Bianchi identities give $\Psi_2^\circ$ and
$\Psi_1^\circ$,
\begin{align}
\sigma^\circ&=\frac{\bar\Psi_4^\circ}{\omega^2},\\
 \Psi_3^\circ&=\ii\omega\eth^\circ\bar\sigma^\circ,\\
 \Psi_2^\circ&= -\eth^{\circ2}\bar\sigma^\circ+\ii\Phi_{22}^\circ/
 {\omega}-2\Lambda^\circ,\\
 \Psi_1^\circ&=\frac{\eth^\circ(\Psi_2^\circ+2\Lambda^\circ)
 +2\Phi_{12}^\circ}{-\ii\omega}+\Phi_{01}^\circ,\\
 h_{nm}^\circ&=\eth'{}^\circ\sigma^\circ\,.
\end{align}
These coefficients fix the homogeneous solutions that remain after
imposing asymptotic decay and the residual gauge choice.

\subsection{Gauge transformation}
\label{sec:gauge-transformation}

The outer reconstruction supplies the metric at $r_c$ in the OLG.
To use it as initial data for transport along $n^a$, we must first
express it in the ILG. Let
$\xi^a=\sum_{j\geq1}\epsilon^j\xi^a_{(j)}$ generate the map
$g^{\mathrm{in}}=e^{-\mathcal L_\xi}g^{\mathrm{out}}$.
The metric jump at order $k$ is
$\Delta h^{(k)}_{ab}=h^{(k),\mathrm{out}}_{ab}-h^{(k),\mathrm{in}}_{ab}$.
The full jump expands as
\begin{equation}
 g^{\mathrm{out}}_{ab}-g^{\mathrm{in}}_{ab}
 =\bigl[(1-e^{-\mathcal L_\xi})g^{\mathrm{out}}\bigr]_{ab}
 =\sum_{k\geq1}\epsilon^k\Delta h^{(k)}_{ab}.
 \label{eq:gauge-metric-jump}
\end{equation}
At order $k$, the generator $\xi^a_{(k)}$ enters the metric jump only
through the Lie derivative of the background. Subtracting this term
defines the nonlinear part of the jump,
\begin{equation}
 \mathcal G^{(k)}_{ab}
 \equiv \Delta h^{(k)}_{ab}-2\nabla_{(a}\xi^{(k)}_{b)}.
\end{equation}
Expanding the gauge map in Eq.~\eqref{eq:gauge-metric-jump} shows that
$\mathcal G^{(k)}_{ab}$ depends only on lower-order generators and
outgoing-gauge metric perturbations. Appendix~\ref{app:reconstruction-system}
gives its explicit form through third order.

The ingoing gauge condition $n^b h^{(k),\mathrm{in}}_{ab}=0$ gives
the equation for $\xi^a_{(k)}$,
\begin{equation}
 2n^b\nabla_{(a}\xi^{(k)}_{b)}=n^b B^{(k)}_{ab}.
\end{equation}
Here $B^{(k)}_{ab}$ is the outgoing-gauge metric perturbation with
the known nonlinear part of the jump subtracted,
\begin{equation}
 B^{(k)}_{ab}\equiv h_{ab}^{(k),\mathrm{out}}-\mathcal G^{(k)}_{ab}.
\end{equation}
With the order label suppressed, the tetrad decomposition is
$\xi^a=-\xi_n\ell^a-\xi_\ell n^a+\xi_m\bar m^a+\xi_{\bar m}m^a$.
We fix the integration constants by setting the generator to zero at
$r_c$, so the map fixes the interface pointwise. The tetrad projections
form a triangular transport system. We solve first for $\xi_n$, then for
$\xi_m$ and $\xi_{\bar m}$, and finally for $\xi_\ell$,
\begin{align}
 \Th'\xi_n&=B_{nn}/2,\\
 (\Th'+\rho')\xi_m&=B_{nm}-(\eth+\tau)\xi_n,\\
 (\Th'+\bar\rho')\xi_{\bar m}
 &=B_{n\bar m}-(\eth'+\bar\tau)\xi_n,\\
 \Th'\xi_\ell&=B_{\ell n}-\Th\xi_n
 \nonumber\\
 &-(\tau'+\bar\tau)\xi_m-(\tau+\bar\tau')\xi_{\bar m}.
\end{align}
The generator and its derivatives give the metric jump through
Eq.~\eqref{eq:gauge-metric-jump}. The reduced curvature must also be
matched in the appropriate gauge. Since the background extreme Weyl
scalars vanish in a principal tetrad, their linear variations vanish on
$\mathcal L_{\xi_{(k)}}g^{(0)}_{ab}$. The reduced curvature jumps
therefore come from the lower-order terms in the finite gauge map.
Appendix~\ref{app:reconstruction-system} gives the corresponding jump
conditions for the separated fields.

\subsection{Inner metric reconstruction}
\label{sec:ingoing-system}

The gauge-transformed outer metric and its derivatives at $r_c$ supply
the initial data for all transport equations toward the horizon.
In the ILG, the transport
direction is $n^a$ and the curvature input is the reduced $\Psi_4$.
GHP priming exchanges the principal null directions and interchanges
$m^a$ and $\bar m^a$, so the outer shear and expansion equations give
their inner counterparts. As in the outer domain, the shear gives the
trace-free angular metric and the expansion gives its trace,
\begin{align}
 (\Th'-\rho'-\bar\rho')\sigma'&=\Psi_4,\\
 (\Th'+\rho'-\bar\rho')h_{\bar m\bar m}&=-2\sigma',\\
 (\Th'-2\rho')\delta\rho'&=\Phi_{22},\\
 (\Th'+\rho'-\bar\rho')h_{m\bar m}&=-2\delta\rho',\\
 \delta\bar\rho'&=\delta\rho'
 +h_{m\bar m}(\rho'-\bar\rho').
\end{align}
With the angular metric determined, we recover the mixed component
$h_{\ell\bar m}$ from $\delta\tau'$. The primed Bianchi identity
supplies the required $\Psi_3$ from $\Psi_4$ and the effective Ricci
source,
\begin{align}
 (\Th'-4\rho')\Psi_3&=(\eth-\tau)\Psi_4
 \nonumber\\
 &+(\Th'-2\bar\rho')\Phi_{21}-(\eth'-\bar\tau)\Phi_{22},\\
 \delta\tau'_-&=\tfrac12h_{\bar m\bar m}(\bar\tau'-\tau)
 +\tfrac12h_{m\bar m}(\tau'-\bar\tau),\\
 \Th'\delta\tau'={}&\Psi_3+\Phi_{21}+\rho'\delta\tau'_-
 +(\tau'-\bar\tau)\delta\rho'\nonumber\\
 &+(\bar\tau'-\tau)\sigma'
 +\tfrac12h_{m\bar m}\tau'(\bar\rho'-\rho'),\\
 (\Th'-\bar\rho')h_{\ell\bar m}
 &=-2\delta\tau'-h_{\bar m\bar m}\tau-h_{m\bar m}\bar\tau.
\end{align}
The trace of the linearized Einstein equation closes the inner system
directly for $h_{\ell\ell}$. All metric components on the right-hand side
are already known from transport. The gauge-transformed outer metric
supplies $h_{\ell\ell}$ and its first radial derivative at $r_c$, fixing
the two initial data for the second-order equation
\begin{align}
 &-(\Th'-\rho'-\bar\rho')^2h_{\ell\ell} = 8\pi T^{\mathrm{eff}\,a}{}_a
 \nonumber\\
 &\quad+2(\Th\Th'+\Th'\Th)h_{m\bar m}
 -(\Th'\eth+\eth\Th')h_{\ell\bar m}\nonumber\\
 &\quad-(\Th'\eth'+\eth'\Th')h_{\ell m}
 +\eth^2h_{\bar m\bar m}+\eth'^2h_{mm}\nonumber\\
 &\quad-(\eth\eth'+\eth'\eth)h_{m\bar m}
 -3(\rho'+\bar\rho')\Th h_{m\bar m}\nonumber\\
 &\quad-3(\rho+\bar\rho)\Th' h_{m\bar m}
 +(3\bar\tau+2\tau')\Th' h_{\ell m}\nonumber\\
 &\quad+(3\tau+2\bar\tau')\Th' h_{\ell\bar m}
 +(3\rho'+2\bar\rho')\eth h_{\ell\bar m}\nonumber\\
 &\quad+(2\rho'+3\bar\rho')\eth' h_{\ell m}
 -2(\tau+\bar\tau')\eth h_{\bar m\bar m}\nonumber\\
 &\quad-2(\bar\tau+\tau')\eth' h_{mm}
 +h_{\ell m}(-6\rho'\bar\tau+4\bar\rho'\bar\tau
 -6\bar\rho'\tau')\nonumber\\
 &\quad+h_{\ell\bar m}(4\rho'\tau-6\bar\rho'\tau
 -6\rho'\bar\tau')\nonumber\\
 &\quad+2h_{mm}\bar\tau\tau'+2h_{\bar m\bar m}\tau\bar\tau'\nonumber\\
 &\quad+2h_{m\bar m}\bigl[\rho\rho'+\bar\rho\bar\rho'
 +2\tau\bar\tau+\tau\tau'+\bar\tau\bar\tau'
 +2\tau'\bar\tau'\nonumber\\
 &\hspace{12mm}+\Psi_2^{(0)}+\bar\Psi_2^{(0)}
 -\eth(\bar\tau+\tau')-\eth'(\tau+\bar\tau')\bigr].
\end{align}

\subsection{Contour deformations}
\label{sec:outgoing-prescription}

The reconstructed fields must satisfy outgoing conditions at null infinity
and ingoing conditions at the future horizon. At a damped complex
frequency, the unwanted incoming solution is exponentially subdominant
near infinity on the real radial domain. Its coefficient is therefore
difficult to determine by direct numerical integration. Leaver's
continued-fraction method addresses this difficulty by selecting a
minimal solution of the recurrence for the Jaff\'e-series
coefficients~\cite{Leaver1985}. Hyperboloidal spectral methods instead
use the regularity of the appropriately rescaled fields at the
endpoints~\cite{PanossoMacedo:2019npm,Ripley:2022ypi}. At purely imaginary
frequencies, however, the solutions fail to be minimal and the methods fail.
Therefore, we use complex continuation in radius to help resolve the boundary conditions,
solving all equations on a complex contour in $r$.

At nonlinear order, the contour choice must also be compatible with
source construction. All parent fields entering a product must be
evaluated at the same radial contour, so their contours cannot be
chosen independently according to each parent's frequency. Moreover,
analytic conjugation sends $R$ to $\bar R$. To evaluate a field and its
barred partner on a common contour, we therefore solve for the fields on
a pair of contours related by reflection across the real axis.

\begin{figure}[t]
 \centering
 \includegraphics[width=\linewidth]{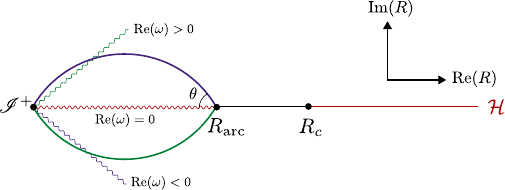}
 \caption{Complex radial contours in $R=1/r$ used in this paper. $\scri^+$ and $R_{\mathrm{arc}}$ are connected via two reflection symmetric arcs. The contour from $R_{\mathrm{arc}}$ to the horizon is on the real axis and contains $R_c$, the radius where we perform the gauge transition. Wavy lines
 indicate Stokes directions for the indicated signs of $\operatorname{Re}\omega$.}
 \label{fig:contour}
\end{figure}

In the compactified coordinate $R=1/r$, we use the contours shown in
Fig.~\ref{fig:contour}. Each arc connects null infinity at $R=0$ to
$R_{\mathrm{arc}}$ on the real axis. From there a common real segment
extends to the horizon and contains the gauge interface $R_c$. The
departure angle $\theta_{\mathrm{arc}}$ is distinct from the polar angle
$\theta$; the explicit maps are given in
Appendix~\ref{app:contour-coordinates}.

Although a continued solution remains analytic, its asymptotic
decomposition into incoming and outgoing waves changes across a Stokes
line. We first impose the outgoing condition on the arc connected to the
real contour without crossing that line: the lower arc for
$\operatorname{Re}\omega>0$, and the upper arc for
$\operatorname{Re}\omega<0$. Imposing outgoing boundary condition on this chosen arc is thus equivalent to imposing outgoing boundary conditions on the real axis. The solution on the reflected arc is not purely outgoing, but can be obtained by continuation of the solution on the other arc. We do this by imposing boundary conditions on this reflected arc where its values on the boundaries---namely $R_{\mathrm{arc}}$ and $0$---are fixed by using the solution from the first solve on the other arc.
This determines the continuation of the same solution on both arcs while accounting for
the change in its asymptotic representation across the stokes line.

For a purely damped driven mode, the real radial axis is a Stokes line
and the source pole lies on the negative imaginary frequency cut.
Appendix~\ref{app:source-pole} shows that taking the cut integral in
principal value selects the average of the two lateral responses as
the particular solution at the driving frequency. We impose the
outgoing condition on each arc in turn, continue each solution to
the opposite arc, and average the fields on both contours.

\section{Nonlinear quasinormal modes}
\label{sec:theory}

Having specified the field equations and their boundary conditions, we
can identify the nonlinear response driven by a prescribed set of
linear QNMs. We label a quasinormal mode by $q=(\ell,m,n,p)$, where $\ell$ and $m$
are its spheroidal angular indices, $n$ is the overtone, and $p=\pm$
labels the frequency branch. Let $\omega_q$ be the frequency of this mode and
$A_q$ its strain amplitude in the spherical $(\ell_q,m_q)$
harmonic.

A linear QNM contributes to the real metric through a term proportional to
$A_q e^{-\ii\omega_q t+\ii m_q\phi}$ and its complex conjugate. We label
the complex conjugated contribution by $\bar q$, with
\begin{equation}
 \omega_{\bar q}=-\bar\omega_q,\qquad
 m_{\bar q}=-m_q,\qquad A_{\bar q}=\bar A_q.
\end{equation}

The spherical amplitude is convenient for comparison with waveform
multipoles, although the separated linear solution is naturally
expressed in spheroidal harmonics. The linear strain and its spherical
projections are related to the spheroidal amplitudes $\mathcal A_q^S$ by

\begin{align}
 h^{(1)}(t,\theta,\phi)
 &=\sum_q\mathcal A_q^S S_q(\theta,\phi)e^{-\ii\omega_qt},\\
 S_q(\theta,\phi)
 &={}_{-2}S_{\ell m}(\theta;-a\omega_q)e^{\ii m\phi}\nonumber\\
 &=\sum_{\ell'}C^q_{\ell'}\,{}_{-2}Y_{\ell'm}(\theta,\phi),\\
 A_q&=C^q_{\ell_q}\mathcal A_q^S.
 \label{eq:parent-normalization}
\end{align}

Here $C^q_{\ell'}$ is the spherical--spheroidal mixing coefficient. Using
$A_q=C^q_{\ell_q}\mathcal A_q^S$ to normalize each parent removes the
arbitrary normalization of its angular eigenfunction from the coupling
ratios. Parent and output amplitudes must also refer to the same time
origin; for comparison with the Letter, we take $t=0$ at the peak of
$|h_{22}|$.

The nonlinear source contains products of these Fourier contributions.
We denote a product by $Q=q_1\cdots q_k$, allowing each factor to be
barred or unbarred, with perturbative order $|Q|=k$.
Its frequency and azimuthal number are
$\omega_Q=\sum_{i=1}^k\omega_{q_i}$ and
$m_Q=\sum_{i=1}^k m_{q_i}$. The label $Q$ includes every interaction
with these parent factors, including those mediated by lower-order
nonlinear fields. For example, coupling the responses associated with
$q_1\cdots q_j$ and $q_{j+1}\cdots q_k$ contributes to the same product
as the direct order-$k$ source. Each contribution carries the common
amplitude factor $\prod_i A_{q_i}$.

%

For a fixed product $Q$, we select the monochromatic particular solution
of the sourced Teukolsky equation at $\omega_Q$, with outgoing behavior
at infinity and ingoing behavior at the horizon under the prescription
above. Away from a linear QNM frequency, these conditions fix the
solution at that frequency. Independently added homogeneous radiation
would describe an additional excitation and is excluded from the
coupling response. At null infinity the resulting strain has the form

  \begin{equation}
    h^Q(t,\theta,\phi) = \sum_{\ell} A^Q_{\ell m_Q} e^{-i\omega_Q t} {}_{-2} Y_{\ell m_Q}(\theta, \phi).
  \end{equation}
The $Q$ component of a field is the sum of all terms proportional to the
parent amplitude product $\prod_i A_{q_i}$. We denote it by a superscript
$Q$. Thus $h^Q$ is the $Q$ component of the strain, and $A^Q_{\ell m_Q}$
is its amplitude in the spherical multipole $(\ell,m_Q)$.
The leading $\Psi_4^Q$ coefficient supplies this
amplitude through the projection and strain conversion in
Eq.~\eqref{eq:psi4-amplitude}. Since the equation for the target field is
linear and its source carries $\prod_i A_{q_i}$, the extracted amplitude
is proportional to the same parent product. We therefore define

  \begin{equation}
 \ratio^Q_{\ell m}
 =\frac{A^Q_{\ell m}}{\prod_{i=1}^k A_{q_i}}\,.
 \label{eq:nonlinear-ratio}
\end{equation}

The ratio $\ratio^Q_{\ell m}$ depends only on the Kerr mass and spin. The parent amplitudes
retain the dependence on the merger or other initial data that excited
them. Computing $\ratio^Q_{\ell m}$ thus separates the response of the
remnant from the strength of its excitation.

\subsection{Mirror modes}
\label{sec:mirror-modes}

Kerr's reflection symmetry maps $q=(\ell,m,n,p)$ to the mirror QNM
$q^\star=(\ell,-m,n,-p)$, with $\omega_{q^\star}=-\bar\omega_q$.
The mode $q^\star$ should not be confused with $\bar{q}$---$q^\star$ is an independent QNM mode related to $q$ by reflection symmetry, whereas $\bar{q}$ labels a component of the metric generated by the $q$ QNM.
The amplitude of $\bar q$ is fixed by $A_q$ through complex conjugation, but $A_{q^\star}$ is independent. By convention, these operations are involutions, so $\bar{\bar{q}} = q$ and $(q^\star)^\star = q$.

Notice that $q$ and $\overline{q}^\star$ have the same frequency and
azimuthal number and can thus enter the strain with different amplitudes.
For a nonlinear product $Q$, let $\langle Q\rangle$ be the family of
distinct products obtained by replacing modes $q_i$ by $\bar{q}^\star$  on any subset
of the parent modes. 
The strain at their common frequency is the coherent sum
 \begin{equation}
  A^{\langle Q\rangle}_{\ell m}
  =\sum_{Q'\in\langle Q\rangle}
  \ratio^{Q'}_{\ell m}\prod_{q_i'\in Q'} A_{q_i'}.
  \label{eq:channel-sum}
\end{equation}
There are up to $2^{|Q|}$ distinct channels, with fewer when a parent
is repeated. For a fixed ordering of the parent modes, it is convenient to label 
modes in $Q'\in \langle Q \rangle$ by a list of signs $C=(c_1,\ldots,c_{|Q|})$, where $c_i$ are signs $+$ or $-$.  If the mode $q_i$ is unbarred, $c_i=+$ and if it is barred $c_i=-$.
The all-conjugated channel $C=(-,\ldots,-)$ has vanishing outgoing
strain at quadratic order~\cite{KheraMaYang2025}. Appendix~\ref{app:all-conjugated}
shows that its strain coupling vanishes at every nonresonant driven
order when the amplitudes are extracted in a common Bondi frame. The metric
in this channel can still source radiation at the next order.

For perturbations with equatorial reflection symmetry, as in a
nonprecessing binary coalescence, the linear amplitudes obey
\begin{equation}
  \label{eq:eq-parity-amplitude}
  A_{q^\star} = (-1)^{\ell_q} \bar{A}_{q}\,.
\end{equation}
Each amplitude product in Eq.~\eqref{eq:channel-sum} is then proportional
to the reference product $\prod_{i=1}^k A_{q_i}$.  The shared-frequency amplitude
therefore factorizes as
\begin{align}
 A^{\langle Q\rangle}_{\ell m}
 &=Z^Q_{\ell m}\prod_{i=1}^k A_{q_i},
 \label{eq:nonprecessing-factorization}\\
 Z^Q_{\ell m}
 &=\sum_{Q'\in\langle Q\rangle} \mathcal{P}(Q,Q')\ratio^{Q'}_{\ell m}.
 \label{eq:nonprecessing-ratio}
\end{align}
Here $\mathcal{P}(Q, Q')$ is the sign obtained from multiplying the parity $(-1)^{\ell_{q_i}}$
for each $q_i$ where there is a change in sign in its respective channel labels $C$ between $C'$. For instance, if $Q = I_0 I_1 \bar{I}_2$ and $Q' = \overline{I_0^\star} I_1 I_2^\star$, we have $C=(+,+,-)$, $C'=(-,+,+)$ and $\mathcal{P}(Q, Q') = (-1)^{\ell_{I_0} + \ell_{I_2}} = 1$, because both $I_0$ and $I_2$ have $\ell=2$.

\section{Numerical implementation}
\label{sec:numerics}
To extract the outgoing radiation and impose the horizon condition on the
same grid, we use the hyperboloidal slicing of Ref.~\cite{Ripley:2022ypi,PanossoMacedo:2019npm}. In the compactified
coordinate $R=1/r$, the exterior runs from future null infinity at $R=0$
to the future horizon at $R=R_H$. We use a principal null tetrad regular
at both boundaries (Appendix~\ref{app:kerr-operators}). We represent tensors in the null tetrad components. For each tetrad
component $F$ of a tensor, we write
\begin{equation}
 F=R^w\widehat F(R,\theta)e^{\ii(m\phi-\omega t)},
 \label{eq:fourier-convention}
\end{equation}
choosing $w$ from the asymptotic properties of that tensor component. The rescaled field is finite at
$R=0$, where its value gives the leading asymptotic coefficient.

Each arc from $R=0$ to $R_{\mathrm{arc}}$ is divided into $n_R^l$
equal subdomains. The arcs join a common real segment from
$R_{\mathrm{arc}}$ to $R_H$, divided into $n_R^r$ equal subdomains.
Thus each contour from null infinity to the horizon has $n_R=n_R^l+n_R^r$
subdomains, each with $N$ Legendre--Gauss--Lobatto nodes including both endpoints.
In the angular dimension we use $N_\theta$ Gauss--Legendre nodes in $\cos\theta$, which form the collocation nodes where we represent the fields. The radial and angular differentiation are performed using the standard collocation differentiation matrices~\cite{Kopriva2009}.
The resulting linear systems can be ill-conditioned, therefore to limit the
amplification of roundoff errors, we solve them in extended precision using the \texttt{MultiFloats} Julia library~\cite{ZhangAiken2025}.

\subsection{Teukolsky equations}

\subsubsection{Linear QNMs}
The Teukolsky--Starobinsky identities (TSI) ensure that the linear Weyl
scalars $\Psi_0^{(1)}$ and $\Psi_4^{(1)}$ describe the same vacuum
metric perturbation. We solve the homogeneous Teukolsky equation for
each scalar using methods in~\cite{Ripley:2022ypi} and use the TSI identities to fix their
relative normalization. In GHP form the identities read~\cite{Pound:2021qin}
\begin{align*}
\Th^4(\zeta^4\Psi_4^{(1)})
  &= (\eth')^4(\zeta^4\Psi_0^{(1)})-3M_f\mathcal L_t\bar\Psi_0^{(1)},\\
(\Th')^4(\zeta^4\Psi_0^{(1)})
  &= \eth^4(\zeta^4\Psi_4^{(1)})+3M_f\mathcal L_t\bar\Psi_4^{(1)}.
\end{align*}
Here $\zeta=r-\ii a\cos\theta$, and $\mathcal L_t$ is the GHP Lie
derivative along the stationary Killing vector $t^a$.

For a single parent $q$, we take $\Psi_4^{(1)}$ to contain only the
$q$ component. The two terms on the right of the second identity then
carry $(\omega_q,m_q)$ and $(-\bar\omega_q,-m_q)$, respectively.
Thus $\Psi_0^{(1)}$ contains both $q$ and $\bar q$, with amplitudes
proportional to $A_q$ and $\bar A_q$. Both Weyl scalars are gauge
invariant at this order, so we match each field and its first radial
derivative continuously at $R_c$ even though the reconstruction there
changes from outgoing to ingoing light-cone gauge.

\subsubsection{Sourced nonlinear modes}

At nonlinear order both Weyl scalars are sourced by the same effective
stress-energy tensor, which we construct from the lower-order metric.
For a product $Q$ of order $k$, $\mathcal R^Q_{ab}$ is the nonlinear
Ricci tensor for that product. It contains all contributions to the
Ricci tensor built from metric perturbations of orders below $k$,
\begin{equation}
 \mathcal R^Q_{ab}\equiv R^Q_{ab}-R^{(1)}_{ab}.
 \label{eq:lower-order-ricci}
\end{equation}
Here $R^Q_{ab}$ is the $Q$ component of the full Ricci tensor, and
$R^{(1)}_{ab}$ is the Ricci tensor linearized about Kerr and evaluated
on $h^Q_{ab}$. The vacuum equation $R^Q_{ab}=0$ therefore gives
$R^{(1)}_{ab}[h^Q]=-\mathcal R^Q_{ab}$. On each side of $R_c$, we
compute $\mathcal R^Q_{ab}$ by taking the $Q$ component of the Ricci tensor
of the metric through order $k-1$. At cubic order this includes terms that are cubic in $h^{(1)}$ and
 bilinear in $h^{(1)}$ and $h^{(2)}$.
Applying $\mathcal S_4$ of Eq.~\eqref{eq:S4-eqn}
and its GHP prime $\mathcal S_0$ to the resulting $Q$ component of the effective
stress-energy tensor of Eq.~\eqref{eq:order-k-source} gives $S_4^Q$ and
$S_0^Q$. For $S_0^Q$ in the outer domain, we use the equivalent Weyl-divergence
form of Appendix~\ref{app:bianchi-sources} so that terms with slower
radial falloff cancel analytically before we evaluate the source on
the grid. This avoids numerical cancellations that reduce numerical precision.

We seek the solution of Eq.~\eqref{eq:teukolsky-eq} that is outgoing
at null infinity and ingoing at the future horizon, using the symmetric
contour prescription of Sec.~\ref{sec:outgoing-prescription} for purely
imaginary intermediate frequencies. With this prescription, the boundary
conditions fix the solution uniquely whenever $\omega_Q$ differs from
every linear QNM frequency.

For the radial solve we use fields that are finite at null infinity and separate the Teukolsky equations.
With $R=1/r$, $\zeta=r-\ii a\cos\theta$, and
$\Sigma=r^2+a^2\cos^2\theta$, the fields and their sources that we use are
\begin{align}
\label{eq:regularized-teukolsky-fields}
 \psi_0^Q &= R^{-5}\Psi_0^Q, & s_0^Q &= 8\pi\Sigma R^{-5}S_0^Q,\nonumber \\
 \psi_4^Q &= R^3\zeta^4\Psi_4^Q, & s_4^Q &= 8\pi\Sigma R^3\zeta^4 S_4^Q.
\end{align}
We expand $s_0^Q$ and $s_4^Q$ in spin-weighted spheroidal harmonics at
the frequency and azimuthal number $(\omega_Q,m_Q)$ of the parent
product~\cite{MaYang2024,KheraMaYang2025}. At each radial node, we
determine the coefficients by matching the sources at all $N_\theta$
angular nodes $\theta_j$,
\begin{align*}
 s_0^Q(R,\theta_j)
 &=\sum_\ell s_{0\ell}^Q(R)\,{}_{+2}S_{\ell m_Q}(\theta_j;-a\omega_Q),\\
 s_4^Q(R,\theta_j)
 &=\sum_\ell s_{4\ell}^Q(R)\,{}_{-2}S_{\ell m_Q}(\theta_j;-a\omega_Q).
\end{align*}
Each sum runs from $\ell_{\min}=\max(2,|m_Q|)$ to
$\ell_{\min}+N_\theta-1$. At fixed spin weight, $m_Q$, and $\omega_Q$.
Expanding $\psi_0^Q$ and $\psi_4^Q$ in the same bases separates the
Teukolsky equations. Each source coefficient $s_{i\ell}^Q$ drives one
second-order radial equation for the corresponding field coefficient
$\psi_{i\ell}^Q$.

Solving the radial equations across the gauge interface requires two
additional matching conditions. At nonlinear order the reduced Weyl scalars
depend on the gauge, so each field and its first radial derivative can
jump at $R_c$. For a fixed $Q$, let $\Delta$ denote the outer value
minus the inner value there. Applying the curvature operator to the
metric gauge transformation in Sec.~\ref{sec:gauge-transformation} gives
\begin{align}
\label{eq:discont-Psi-i}
\Delta\Psi_i
  &=\left.\mathcal T_i(\mathcal G^Q)\right|_{R_c},\\
\Delta\partial_R\Psi_i
  &=\left.\partial_R\!\left(\mathcal T_i(\mathcal G^Q)\right)\right|_{R_c}\,,
\end{align}
where $i=0,4$. Here $\mathcal G^Q$ is the $Q$ component of the nonlinear gauge term.
The lower-order metrics
and gauge generators therefore determine both jumps. The discontinuities in~\ref{eq:discont-Psi-i} can be transformed into those of $\psi_i$.

We place $R_c$ at a subdomain boundary with a separate endpoint on
each side. Using Eq.~\eqref{eq:regularized-teukolsky-fields}, we convert
the curvature jumps into jumps in $\psi_i^Q$ and $\partial_R\psi_i^Q$,
differentiating the radial prefactor as well as the Weyl scalar.
We project both jumps onto the same harmonics as $s_i^Q$. For each $\ell$, the
differences in the endpoint values and derivatives must equal the
respective projected jumps. At ordinary subdomain boundaries both
jumps vanish, so the same equations impose continuity. We then solve the linear
radial equations (coordinate expressions in~\ref{eq:radial-teukolsky}) on both the ingoing and outgoing domains, with jump conditions coupling them.

To perform metric reconstruction, we reconstruct $\Psi_0^Q$, $\Psi_4^Q$ from $\psi_0^Q$ and $\psi_4^Q$,
which provide the curvature data for reconstructing the metric
that sources the next order. At the final order, the Teukolsky
solution already gives the outgoing strain. After suppressing the Fourier
phase, we project $(\Psi_4^Q)^\circ=\lim_{R\to0}\Psi_4^Q/R$ onto
spin-weighted spherical harmonics and convert each multipole to a strain
amplitude. For $\omega_Q\ne0$, this gives
\begin{align}
 A^{\Psi_4,Q}_{\ell m_Q}
 &=2\pi\int_0^\pi {}_{-2}\bar Y_{\ell m_Q}(\theta,0)
   (\Psi_4^Q)^\circ(\theta)\sin\theta\,\dd\theta,\nonumber\\
 A^Q_{\ell m_Q}&=\frac{2A^{\Psi_4,Q}_{\ell m_Q}}{\omega_Q^2}.
 \label{eq:psi4-amplitude}
\end{align}

\subsection{Transport equations}

To reconstruct the intermediate metric, we solve outer transport
equations of the form $(\Th-n_1\rho-n_2\bar\rho)X=S$. Writing
$X=\rho^{n_1}\bar\rho^{n_2}Y$ and using $\Th\rho=\rho^2$ and
$\Th\bar\rho=\bar\rho^2$ gives
\begin{equation*}
\Th Y=\frac{S}{\rho^{n_1}\bar\rho^{n_2}}.
\end{equation*}
At fixed $(\omega,m)$ this is a purely radial ODE. The source may
depend on $\theta$, but the same radial operator acts independently
at every angular node.

The homogeneous solution for $X$ scales as $R^{n_1+n_2}$ near null
infinity. When asymptotic flatness allows this falloff, its coefficient
is free and must be fixed by the boundary data of
Sec.~\ref{sec:boundary-data-at-infinity}. When the field must decay
faster, the required falloff excludes the homogeneous contribution and
selects a unique solution. To impose these conditions on the grid, we
write $X=R^w\widehat X$, so the value $\widehat X(0,\theta)$ at the
first node is the coefficient of $R^w$. For $w=n_1+n_2$ we set this
value from the supplied boundary data. For $w>n_1+n_2$ the source
determines it through the endpoint limit of the transport equation,
\begin{equation*}
\widehat X(0,\theta)=\frac{1}{n_1+n_2-w}
\lim_{R\to0}\frac{S(R,\theta)}{R^{w+1}}.
\end{equation*}
In either case we impose the starting value in the first row of the
radial collocation system and pass the value at the far endpoint of
each subdomain to the next. For inner transport the starting data come
from the gauge transformation at $R_c$.

\section{Cubic mode couplings}
\label{sec:cubic}

We consider nonlinear products of the fundamental Kerr QNM
$I_0$ and its first overtone $I_1$, where $I_n=(2,2,n,+)$, together
with their barred counterparts. We denote the frequency
of $I_n$ by $\omega_n\equiv\omega_{I_n}$, so $\bar I_n$ has frequency
$-\overline{\omega_n}$. For example, the quadratic products $I_0^2$ and
$I_0\bar I_0$ have azimuthal numbers $m=4$ and $m=0$ and frequencies
$2\omega_0$ and $\omega_0-\overline{\omega_0}=2\ii\,\mathrm{Im}\,\omega_0$,
respectively. These two intermediate modes contribute to the same cubic
product when $I_0^2$ couples to $\bar I_0$ and $I_0\bar I_0$ couples
to $I_0$. Both contributions and the direct cubic source are proportional
to $A_{I_0}^2\overline{A_{I_0}}$. The resulting cubic frequency,
$2\omega_0-\overline{\omega_0}$, has the same real part as $\omega_0$,
with three times the damping rate of the fundamental.

More generally, two unbarred parents and one barred parent contribute
to $m=2$. This gives six cubic products, $I_0^2\bar I_0$,
$I_0^2\bar I_1$, $I_0I_1\bar I_0$, $I_0I_1\bar I_1$,
$I_1^2\bar I_0$, and $I_1^2\bar I_1$. The coupling ratios for these modes are publicly available at~\cite{github-repo}.

\subsection{Spin dependence}

\begin{figure*}
 \centering
 \includegraphics[width=\textwidth]{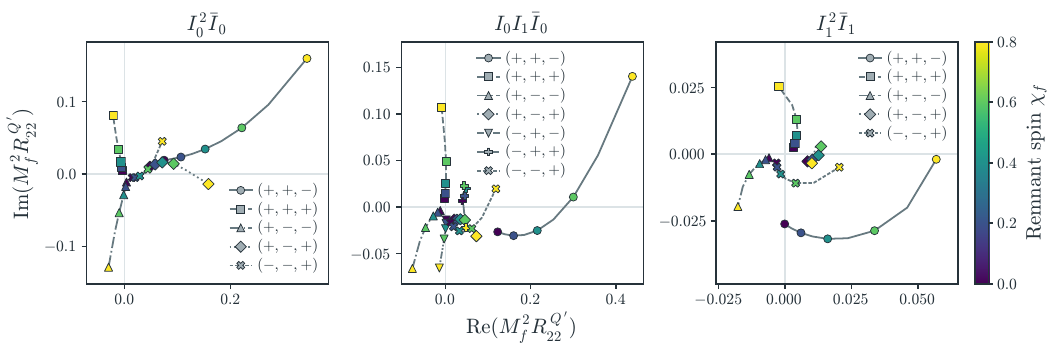}
 \caption{Spin dependence of the individual cubic couplings
 $M_f^2\ratio^{Q'}_{22}$ with $(N,N_\theta)=(64,32)$, 12 subdomains
 on each arc, and 14 on the common real segment. Each curve follows one
 nonzero channel from $\chi_f=0$ to $0.8$ in steps of $0.1$, with colored
 markers every $0.2$ in spin. The signs follow the parent order in each
 panel title, with a minus sign denoting conjugation. The middle panel has
 seven distinct nonzero channels. In each outer panel the first two parents
 are identical, leaving five distinct nonzero channels.}
 \label{fig:spin-channels}
\end{figure*}

Figure~\ref{fig:spin-channels} shows how the $(2,2)$ strain coupling varies
with remnant spin $\chi_f=J_f/M_f^2$ for the cubic products
$I_0^2\bar I_0$, $I_0 I_1\bar I_0$, and $I_1^2\bar I_1$.
For each nonzero channel $Q'$, the complex ratio $\ratio^{Q'}_{22}$ gives
the strain amplitude per unit product of its parent amplitudes.
Results for the other cubic products are available in~\cite{github-repo}.

We compute these couplings with four-limb MultiFloats arithmetic.
Section~\ref{sec:validation} compares them with a coarser calculation
at each spin and examines radial and angular refinement separately at $\chi_f=0.7$.

In all three products, the $(+,+,-)$ channel has the largest coupling
magnitude at every sampled spin, and its magnitude increases with $\chi_f$.
Its phase evolves differently for each product. For example, the imaginary
part changes sign for $I_0 I_1\bar I_0$ and stays negative for $I_1^2\bar I_1$.

In the companion Letter~\cite{KheraYangLetter2026} we use these cubic products
to model the ringdown of a binary black-hole merger in numerical relativity.

\subsection{Numerical accuracy}
\label{sec:validation}

We first test convergence of the reconstructed metrics and the amplitude
ratios at $\chi_f=0.7$. We then compare the amplitude ratios at two
resolutions for every channel and spin in Fig.~\ref{fig:spin-channels}.
The second-order metric supplies
the cubic source, and the computed $\Psi_4^Q$ gives the cubic strain. 
To test the vacuum field equations throughout both gauge domains, we also
reconstruct the third-order metric.
At $\chi_f=0.7$ we refine the radial and angular grids independently,
tracking the Ricci residual in the exterior and the change in the coupling at
infinity. We also test how the couplings depend on arithmetic
precision and on the location of the gauge interface.

\begin{figure}[!htbp]
 \centering
 \includegraphics[width=\linewidth]{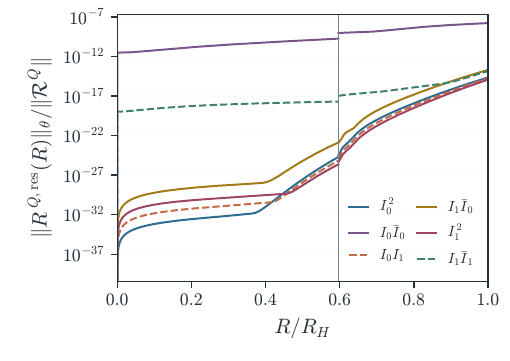}
 \caption{Relative angular norm of the quadratic Ricci residual at
 $\chi_f=0.7$, $N=64$, and $N_\theta=32$. Each profile is normalized
 by the full-contour norm of its source. At $R=R_H$, the largest
 relative angular norm is $1.6\times10^{-8}$ for $I_0\bar I_0$.
 The vertical line marks the gauge interface.}
 \label{fig:quadratic-residuals}
\end{figure}

\begin{figure}[!htbp]
 \centering
 \includegraphics[width=\linewidth]{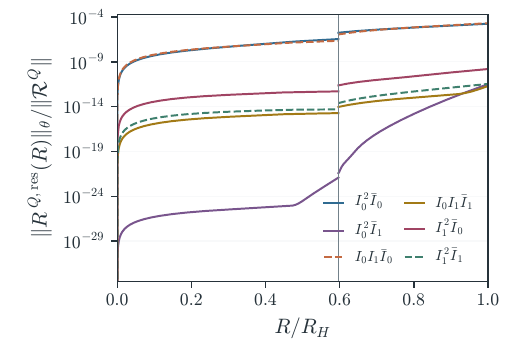}
 \caption{Relative angular norm of the cubic Ricci residual at
 $\chi_f=0.7$, $N=64$, and $N_\theta=32$. Each profile is normalized
 by the full-contour norm of its source. At $R=R_H$, the largest
 relative angular norm is $2.1\times10^{-5}$ for $I_0 I_1\bar I_0$.
 The two largest full-contour residuals $\epsilon_{\mathrm{Ricci}}^Q$
 are $6.1\times10^{-6}$ for this product and $5.6\times10^{-6}$
 for $I_0^2\bar I_0$.
 The vertical line marks the gauge interface.}
 \label{fig:field-residuals}
\end{figure}

\begin{figure*}[!htbp]
 \centering
 \includegraphics[width=\linewidth]{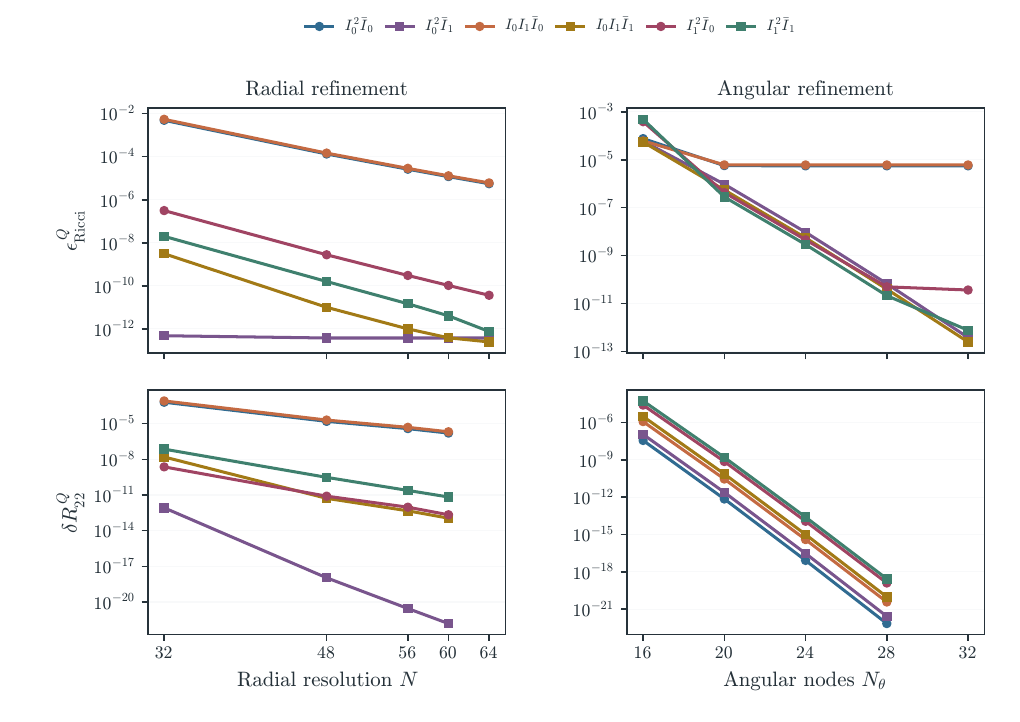}
 \caption{Radial refinement at $N_\theta=32$ (left) and angular
 refinement at $N=64$ (right) for the six cubic products at
 $\chi_f=0.7$. The upper panels show the full-contour Ricci residual
 $\epsilon_{\mathrm{Ricci}}^Q$, normalized by the source norm at each
 resolution. The lower panels show $\delta\ratio^Q_{22}$ for the
 $(+,+,-)$ channel, using the complex coupling of the same product on
 the finest grid, $(N,N_\theta)=(64,32)$, as the reference. Its fractional change is
 zero and is omitted on the logarithmic scale. At $N=60$ the largest
 changes are $2.1\times10^{-6}$ for $I_0 I_1\bar I_0$ and
 $1.6\times10^{-6}$ for $I_0^2\bar I_0$. On the finest grid, the
 largest $M_f^2|\ratio^{Q'}_{22}|$ in the analytically vanishing
 $(-,-,-)$ channel is $1.7\times10^{-8}$ across the three families
 in Fig.~\ref{fig:spin-channels}. For these families, increasing
 the precision at fixed QNM frequency tolerance gives a fractional
 change of at most $1.5\times10^{-15}$ between the two highest
 precisions for both the $(+,+,-)$ coupling and $Z^Q_{22}$.}
 \label{fig:ratio-convergence-plot}
\end{figure*}

\begin{figure*}[!t]
 \centering
 \includegraphics[width=\textwidth]{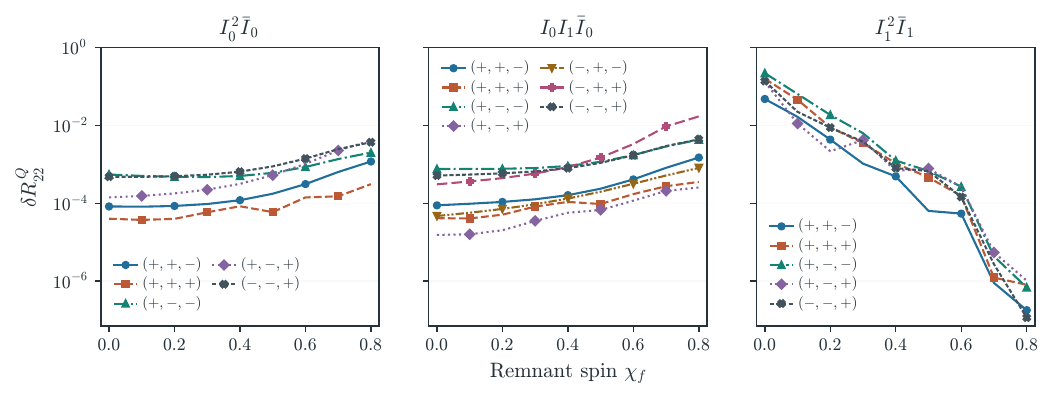}
 \caption{Fractional change $\delta\ratio^Q_{22}$ in the complex coupling
 for the 17 channels in Fig.~\ref{fig:spin-channels}. At each spin we
 compare $(N,N_\theta)=(32,24)$ with two-limb arithmetic to the
 $(64,32)$ four-limb reference, normalizing by the magnitude of the
 reference coupling [Eq.~\eqref{eq:ratio-convergence}]. Both calculations
 use $(n_R^l,n_R^r)=(12,14)$. Of the 153 comparisons, 141 differ by
 less than $1\%$. The largest change is $22.2\%$ for the $(+,-,-)$
 channel of $I_1^2\bar I_1$ at $\chi_f=0$.}
 \label{fig:spin-amplitude-change}
\end{figure*}

For each quadratic or cubic product $Q$, the linearized Ricci tensor of
the reconstructed metric should cancel the nonlinear Ricci tensor
$\mathcal R^Q_{ab}$ of Eq.~\eqref{eq:lower-order-ricci}. We define the
residual Ricci tensor for that product by
\begin{equation}
 R_{ab}^{Q,\mathrm{res}}\equiv R^{(1)}_{ab}[h^Q]+\mathcal R^Q_{ab}.
 \label{eq:residual-ricci-tensor}
\end{equation}
As in Sec.~\ref{sec:numerics}, we write each tetrad component of a tensor $T_{ab}$ as
$T^Q_{AB}=R^{w_{AB}}\widehat T^Q_{AB}(R,\theta)
e^{\ii(m_Q\phi-\omega_Q t)}$, where $w_{AB}$ is the asymptotic decay rate of the $AB$ component. We define the angular norm at fixed $R$ and the norm over
the full radial contour $\mathcal C$ by
\begin{align}
 \|T^Q(R)\|_\theta^2
 &=\sum_{A\leq B}\int_0^\pi
       |\widehat T^Q_{AB}(R,\theta)|^2\sin\theta\,d\theta,
 \label{eq:ricci-angular-norm}\\
 \|T^Q\|^2
 &=\frac{\displaystyle\int_{\mathcal C}\|T^Q(R)\|_\theta^2\,|dR|}
         {\displaystyle\int_{\mathcal C}|dR|}.
 \label{eq:ricci-contour-norm}
\end{align}
The sum counts each of the ten independent components once. We use
Gauss--Legendre quadrature in $\cos\theta$ and Legendre--Gauss--Lobatto
quadrature on each radial element, with the Jacobian for arc length
along the complex arc in $\mathcal C$. We follow the outgoing contour for each frequency.
For purely imaginary frequencies we average the squared angular norms
on the two reflected arcs and count the common real segment once.

The relative Ricci residual is defined as
\begin{equation}
 \epsilon_{\mathrm{Ricci}}^Q
 =\frac{\|R^{Q,\mathrm{res}}\|}{\|\mathcal R^Q\|}\,,
 \label{eq:relative-ricci-residual}
\end{equation}
and is a measure of the errors in the vacuum Einstein equations.
We first study the radial dependence of the residual by plotting its relative angular
norm $\|R^{Q,\mathrm{res}}(R)\|_\theta/\|\mathcal R^Q\|$ at each
radius in Fig.~\ref{fig:quadratic-residuals} and Fig.~\ref{fig:field-residuals}.  
For each nonzero coupling, we measure the fractional
change in the complex ratio relative to a reference calculation for
the same product and multipole,
\begin{equation}
 \delta\ratio^Q_{\ell m}
 =\frac{|\ratio^Q_{\ell m}-\ratio^Q_{\mathrm{ref},\ell m}|}
       {|\ratio^Q_{\mathrm{ref},\ell m}|}.
 \label{eq:ratio-convergence}
\end{equation}
The reference ratio $\ratio^Q_{\mathrm{ref},\ell m}$ is the amplitude ratio
on the finest grid.
For the analytically vanishing channel we use the absolute magnitude
of the computed ratio.

On the finest grid the quadratic and cubic residual profiles all peak
at the horizon (Figs.~\ref{fig:quadratic-residuals}
and~\ref{fig:field-residuals}). The largest quadratic residual occurs
for the purely damped product $I_0\bar I_0$. The two cubic products
it sources, $I_0^2\bar I_0$ and $I_0 I_1\bar I_0$, also have the
largest integrated residuals. For these two products, radial refinement
continues to reduce the residual after it has leveled off under angular
refinement (Fig.~\ref{fig:ratio-convergence-plot}). Angular resolution
matters more for the first-overtone product $I_1^2\bar I_1$, whose
near-horizon residual falls by orders of magnitude as the angular grid
is refined
(Fig.~\ref{fig:near-horizon-angular-resolution}).

At $\chi_f=0.7$, the two products that contain $I_0\bar I_0$ have the most
resolution-sensitive $(2,2)$ couplings at infinity. For both, the
final radial refinement changes the coupling more than either the
final angular refinement or moving the gauge interface across the
fixed mesh (Figs.~\ref{fig:ratio-convergence-plot}
and~\ref{fig:transition-robustness}). Increasing the arithmetic
precision at fixed grid and QNM frequency tolerance has a much smaller
effect on the couplings in all three families tested. The
$I_1^2\bar I_1$ coupling does change appreciably when we lower the
precision and relax the frequency tolerance together. The all-conjugated
channel provides an independent test with a known exact answer. Its
$(2,2)$ coupling vanishes analytically, so the magnitude plotted in
Fig.~\ref{fig:all-negative-spin} measures the absolute error in a separate spin sweep.

The complex amplitude ratios agree to within one percent between the two
resolutions for most channels and spins in Fig.~\ref{fig:spin-amplitude-change}.
The largest differences occur for $I_1^2\bar I_1$ at low spin, where all
five channels show their largest change in the Schwarzschild limit.

\begin{figure}[!htbp]
 \centering
 \includegraphics[width=\linewidth]{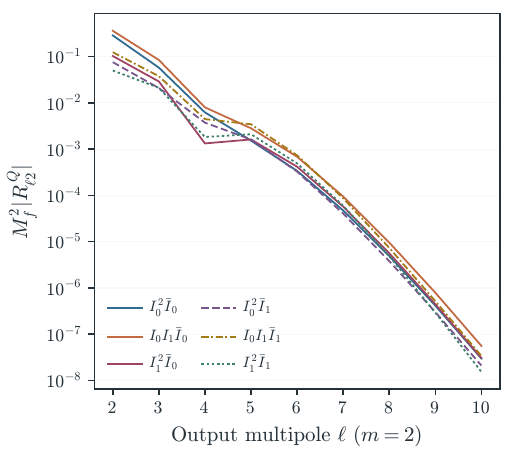}
 \caption{Magnitude of the cubic coupling $M_f^2|\ratio^Q_{\ell 2}|$
 at $\chi_f=0.7$ on the $(N,N_\theta)=(64,32)$ grid. Each curve
 follows the $(+,+,-)$ channel of one of the six cubic products.
 Retaining only $2\leq\ell\leq4$ changes the angular strain by
 less than $4\%$ for each product, measured by the root-mean-square
 difference over the sphere relative to the root-mean-square strain
 through $\ell=10$.}
 \label{fig:multipole-couplings}
\end{figure}

We can also assess the error from truncating the spherical-harmonic
expansion of the outgoing strain. For the $(+,+,-)$ channel of all
six products, the coupling magnitude falls approximately exponentially
with $\ell$ (Fig.~\ref{fig:multipole-couplings}). The lowest few
multipoles therefore reproduce the angular strain pattern closely
when compared with the expansion through $\ell=10$.

\section{Discussion and conclusions}
\label{sec:discussion}

Ringdown models are susceptible to overfitting when each nonlinear
frequency is assigned a free complex amplitude. Over a short fitting
interval, modes with nearby complex frequencies can compensate for one
another, giving a close fit to the strain even when the individual
excitations are poorly determined. Our framework constrains these
amplitudes from first principles. For given remnant mass and spin, the
field equations determine a coupling coefficient that relates each
nonlinear amplitude to the product of its freely decaying parent
amplitudes. A fit can therefore include the driven radiation using
the same parameters that describe the linear excitations. The
coefficients apply to any merger with the same remnant parameters.

At cubic order, we can measure the imprint of the backreaction of the radiation on 
itself. A linear
mode and its conjugate drive an axisymmetric perturbation that includes
changes in the black hole's mass and spin. Coupling this perturbation
back to the linear mode contributes to the cubic amplitude alongside
the other interactions driven by the same parents. The combined
response can enter the dominant $(2,2)$ multipole at a frequency close
to a linear overtone. A linear fit ignoring such effects thus creates biases in the fitted linear amplitudes. In the companion Letter~\cite{KheraYangLetter2026},
we analyzed numerical relativity waveforms using the predicted cubic amplitude ratios that corrected the biases in the measured linear amplitudes and also found improved fits of the waveform when cubic modes are included. 

The same calculation makes a prediction beyond the multipole used
for the fit. For a nonprecessing merger, parent amplitudes inferred
from the dominant multipole determine the magnitude and phase of the
cubic signal in $(3,2)$, including interference between channels at
a common frequency. Comparing this prediction with the $(3,2)$ strain
in the same simulation would test the nonlinear Kerr response. Mergers
with different parent excitations provide further tests of the same
coupling coefficients at fixed remnant parameters.

These predictions apply once the parents are freely decaying, when
the coefficient $A_q$ of $e^{-\ii\omega_q u}$ is constant in retarded
time $u$. Closer to merger the source can continue to excite the
parents, and $A_q(u)$ can evolve in both magnitude and
phase~\cite{DeAmicisEtAl2026Dynamical,DeAmicisEtAl2026DynamicalII,SuEtAl2026Kerr}.
Extending the calculation to time-dependent sources would allow us
to follow the buildup of the cubic response and test when it approaches
the free-decay prediction in numerical-relativity waveforms.

\acknowledgements
\vspace{0.2cm}
We thank Yanbei Chen for insightful discussions. HY is supported by the Natural Science Foundation
of China (Grant 12573048). NK is supported by the Shuimu
fellowship of Tsinghua University. This work used the \texttt{qnm} Python package~\cite{Stein:2019mop}.
We used Large Language Models for assistance with code and polishing the language of the paper. The authors reviewed and verified the results.

\appendix

\section{Hyperboloidal coordinates and the Teukolsky equations}
\label{app:kerr-operators}
\label{sec:coordinates}

The compactified coordinates place both radiative boundaries on the grid.
They also make the powers of $R$ needed to extract the asymptotic strain
explicit in the separated equations below.


\subsection{Hyperboloidal coordinates}
\label{app:hyperboloidal-coordinates}

Starting from Boyer--Lindquist coordinates $(t_{\rm BL},r,\theta,\phi_{\rm BL})$,
we pass first to ingoing Kerr coordinates $(v,r,\theta,\phi)$ and then
to the hyperboloidal time $t$. The resulting slices cross the future
horizon and approach cuts of constant retarded time at future null
infinity~\cite{Zenginoglu2011}. We use the same origins of $t$ and $\phi$ for all parent and
output modes. With $a=M_f\chi_f$ and $\Delta=r^2-2M_fr+a^2$, the
coordinate transformation is
\begin{align}
 \dd v&=\dd t_{\rm BL}+\frac{r^2+a^2}{\Delta}\dd r,&
 \dd\phi&=\dd\phi_{\rm BL}+\frac a\Delta\dd r,\\
 t&=v-2r-4M_f\log(r/M_f),& R&=r^{-1}.
 \label{eq:coordinate-map}
\end{align}

The compactified exterior extends from $R=0$ to
$R_H=(M_f+\sqrt{M_f^2-a^2})^{-1}$. With $\Sigma=r^2+a^2\cos^2\theta$,
the combinations $d=R^2\Delta$ and $\Sigma_R=R^2\Sigma$ remain finite
at infinity and can be written as
\begin{align}
 d&=1-2M_fR+a^2R^2,\qquad z_\pm=1\pm\ii aR\cos\theta,\\
 \Sigma_R&=z_+z_-=1+a^2R^2\cos^2\theta.
\end{align}

\subsection{Kerr metric}

In these coordinates the Kerr metric is regular at the future horizon.
Its angular part grows as $R^{-2}$ at null infinity, which motivates
keeping the radial weights explicit in the field equations. To write
the line element, we introduce $F=1-2M_fr/\Sigma$ and
$H=\partial_r(v-t)$, or equivalently
\begin{align}
 F&=1-\frac{2M_fR}{\Sigma_R},&
 H&=2(1+2M_fR).
\end{align}

The line element then becomes
\begin{align}
 \dd s^2={}&-F\,\dd t^2+\frac{2(FH-1)}{R^2}\dd t\,\dd R\nonumber\\
 &+\frac{H(2-FH)}{R^4}\dd R^2+\frac{\Sigma_R}{R^2}\dd\theta^2
 \nonumber\\
 &-\frac{4M_faR\sin^2\theta}{\Sigma_R}\dd t\,\dd\phi\nonumber\\
 &+\frac{2a\sin^2\theta}{R^2}
   \left(1+\frac{2M_fRH}{\Sigma_R}\right)\dd R\,\dd\phi\nonumber\\
 &+\frac{\sin^2\theta}{R^2}
   \left(1+a^2R^2+\frac{2M_fa^2R^3\sin^2\theta}{\Sigma_R}\right)
   \dd\phi^2.
 \label{eq:kerr-metric}
\end{align}

\subsection{Principal tetrad and background coefficients}

Boosting the Kinnersley tetrad by $\ell=d\ell_K$ and $n=d^{-1}n_K$
makes the principal tetrad regular across the future horizon while
preserving the spin phase of $m$. The only nonzero inner products are
those between $\ell$ and $n$ and between $m$ and $\bar m$, so the
background metric takes the form
\begin{equation}
 g^{(0)}_{ab}=-2\ell_{(a}n_{b)}+2m_{(a}\bar m_{b)},\qquad
 \ell\cdot n=-1,\quad m\cdot\bar m=1.
 \label{eq:null-metric}
\end{equation}

In the coordinate order $(t,R,\theta,\phi)$ the tetrad legs are
\begin{align}
 \ell^a&=\left(4M_fR^2(2M_f-a^2R),-R^2d,0,2aR^2\right),\\
 n^a&=\Sigma_R^{-1}\left(1+2M_fR,R^2/2,0,0\right),\\
 m^a&=\frac R{\sqrt2z_+}
 \left(\ii a\sin\theta,0,1,
                \frac{\ii}{\sin\theta}\right),\\
 \bar m^a&=\frac R{\sqrt2z_-}
 \left(-\ii a\sin\theta,0,1,
                \frac{-\ii}{\sin\theta}\right).
 \label{eq:explicit-tetrad}
\end{align}

The principal null congruences are geodesic and shear-free, so
$\kappa=\kappa'=\sigma=\sigma'=0$ on the background. The remaining
weighted optical coefficients and the background Weyl scalar entering
the field equations are
\begin{align}
 \rho&=-Rd/z_-,\\
 \rho'&=R/(2z_-^2z_+),\\
 \tau&=-\ii aR^2\sin\theta/(\sqrt2\Sigma_R),\\
 \tau'&=-\ii aR^2\sin\theta/(\sqrt2z_-^2),\\
 \Psi_2^{(0)}&=-M_fR^3/z_-^3.
\end{align}

\subsection{Coordinate GHP operators}
\label{sec:coordinate-operators}

In this subsection and the next, we express lengths and times in units
of the remnant mass, $M_f=1$.

After suppressing the Fourier phase, we apply each coordinate
derivative to the full radial field $R^w\widehat\eta$. In a chain of
GHP derivatives, each operator acts with the type $(p,q)$ of the
preceding result. The operators $\Th,\Th',\eth,\eth'$ shift the
type by $(1,1)$, $(-1,-1)$, $(1,-1)$, and $(-1,1)$, respectively.
In the compactified coordinates they take the form
\begin{align}
 \Th\eta={}&R^2\left[-d\partial_R+2\ii am+(a^2R-1)(p+q)\right.
 \nonumber\\
 &\hspace{8mm}\left.+4\ii a^2R\omega-8\ii\omega\right]\eta,\\
 \Th'\eta={}&\frac1{\Sigma_R}\left[\frac{R^2}2\partial_R
 -\ii\omega(1+2R)\right.\nonumber\\
 &\left.\hspace{8mm}-\frac{aR^2\cos\theta[aR\cos\theta(p+q)+\ii(q-p)]}{2\Sigma_R}\right]\eta,\\
 \eth\eta={}&\frac R{z_+}\eth_{\mathbb S^2}\eta
 +\frac{aR\sin\theta(\ii qR+\omega z_+)}{\sqrt2z_+^2}\eta,\\
 \eth'\eta={}&\frac R{z_-}\eth'_{\mathbb S^2}\eta
 +\frac{aR\sin\theta(-\ii pR-\omega z_-)}{\sqrt2z_-^2}\eta.
 \label{eq:coordinate-ghp}
\end{align}

At leading order the angular derivatives reduce to
$\eth^\circ=\eth_{\mathbb S^2}+a\omega\sin\theta/\sqrt2$ and
$\eth'{}^\circ=\eth'_{\mathbb S^2}-a\omega\sin\theta/\sqrt2$,
where the unit-sphere operators act with the spin weight of their
operand,
\begin{align}
 \eth_{\mathbb S^2}&=\frac1{\sqrt2}
 \left[\partial_\theta-\frac{m+s\cos\theta}{\sin\theta}\right],\\
 \eth'_{\mathbb S^2}&=\frac1{\sqrt2}
 \left[\partial_\theta+\frac{m+s\cos\theta}{\sin\theta}\right].
\end{align}

\subsection{Separated Teukolsky equations}

At fixed $(\omega,m)$ we suppress the mode label $Q$. Expanding the
regularized fields of Eq.~\eqref{eq:regularized-teukolsky-fields} in
spheroidal harmonics gives the two curvature fields in compactified
coordinates,
\begin{align}
 \Psi_4&=Rz_-^{-4}\sum_\ell {}_{-2}S_{\ell m}(\theta;-a\omega)\psi_{4\ell},\\
 \Psi_0&=R^5\sum_\ell {}_{+2}S_{\ell m}(\theta;-a\omega)\psi_{0\ell}.
\end{align}

The angular equation determines the eigenvalue $A=A_{s\ell m}$ at
the target frequency. Defining
$\Delta_s=(\sin\theta)^{-1}\partial_\theta(\sin\theta\,\partial_\theta)
-(m+s\cos\theta)^2/\sin^2\theta$, we have
\begin{equation}
 \left[-\tfrac12\Delta_s+as\omega\cos\theta
 -\tfrac12a^2\omega^2\cos^2\theta\right]{}_sS_{\ell m}
 =A_{s\ell m}{}_sS_{\ell m},
\end{equation}

Each eigenvalue enters a radial equation for $\psi_{i\ell}$, with spin
weight $s=2-i$ for $i=0,4$ and primes denoting $R$ derivatives,
\begin{equation}
 p_R\psi_{i\ell}''+q_R\psi_{i\ell}'+v_R\psi_{i\ell}=s_{i\ell},
 \label{eq:radial-teukolsky}
\end{equation}

The homogeneous boundary conditions select the linear QNM frequencies.
For a nonlinear mode the parents already fix $\omega$, and the projected
source $s_{i\ell}$ drives Eq.~\eqref{eq:radial-teukolsky} with coefficients
\begin{align}
 p_R={}&-\tfrac12R^2d,\\
 q_R={}&-R(1+s)+\ii\omega+2a^2R^3(-1+2\ii\omega)
 \nonumber\\
 &+R^2[\ii am+\ii a^2\omega+3+s-8\ii\omega],\\
 v_R={}&A+\tfrac s2(-1+4\ii\omega)
 +\tfrac\omega2(2am+a^2\omega-16\omega)\nonumber\\
 &+a^2R^2(-1+6\ii\omega+8\omega^2)
 \nonumber\\
 &+R(\ii+4\omega)[am+a^2\omega-\ii-\ii s-4\omega].
\end{align}

Using $z_-=R\zeta$ and $\Sigma_R=R^2\Sigma$, the sources whose
harmonic coefficients enter the radial equations are
\begin{align}
 s_4&=8\pi z_-^4\Sigma_RR^{-3}S_4,\label{eq:spin-minus-two-source}\\
 s_0&=8\pi\Sigma_RR^{-7}S_0.\label{eq:spin-plus-two-source}
\end{align}

\subsection{Complex radial contours}
\label{app:contour-coordinates}

Here we detail the precise complex arc contour described the main text. 
The two arcs are labelled by $\varsigma=\pm1$. The lower ($\varsigma=+1$) and upper ($\varsigma=-1$) arcs leave
$R=0$ at an angle of magnitude $0<\theta_{\rm arc}\leq\pi/2$.
Let us parameterize this curve by $\lambda$, which runs from $0$ to $1$. Both arcs reach $R_{\rm arc}$ at $\lambda=1$,
where they join the same real interval extending to the horizon.
The arcs are semicircles for $\theta_{\rm arc}=\pi/2$. For arbitrary
departure angle they have the form
\begin{align}
 R_\varsigma(\lambda)&=c_\varsigma+
 b\,e^{\ii\varsigma[-\pi/2-\theta_{\mathrm{arc}}
                     +2\theta_{\mathrm{arc}}\lambda]},\,
 \label{eq:complex-contour}
\end{align}
where
\begin{align}
    c_\varsigma&=\frac{R_{\mathrm{arc}}}{2}
   (1+\ii\varsigma\cot\theta_{\mathrm{arc}}),&
 b&=\frac{R_{\mathrm{arc}}}{2\sin\theta_{\mathrm{arc}}},\\
\end{align}

\section{Reconstruction and gauge coordinate expressions}
\label{app:closures}
\label{app:reconstruction-system}

For the curvature fields, the interface jumps follow from the
nonlinear gauge terms $\mathcal G^{(k)}$ before the order-$k$
generator is known. Through cubic order these terms are
\begin{align}
  \mathcal G^{(1)}={}&0,\\
  \mathcal G^{(2)}={}&\mathcal L_{\xi_{(1)}}h^{(1),\mathrm{out}}
  -\tfrac12\mathcal L_{\xi_{(1)}}^2g^{(0)},\\
  \mathcal G^{(3)}={}&\mathcal L_{\xi_{(1)}}h^{(2),\mathrm{out}}
  +\mathcal L_{\xi_{(2)}}h^{(1),\mathrm{out}}\nonumber\\
  &-\tfrac12\mathcal L_{\xi_{(1)}}^2h^{(1),\mathrm{out}}\nonumber\\
  &-\tfrac12(\mathcal L_{\xi_{(1)}}\mathcal L_{\xi_{(2)}}
  +\mathcal L_{\xi_{(2)}}\mathcal L_{\xi_{(1)}})g^{(0)}
  +\tfrac16\mathcal L_{\xi_{(1)}}^3g^{(0)}.
\end{align}

At $R_c$ we use $\widehat\Psi_4=\Psi_4/R$ and
$\widehat\Psi_0=\Psi_0/R^5$ to express these jumps in the variables
of the separated radial equations.
Before angular projection, $\psi_0=\widehat\Psi_0$ and
$\psi_4=z_-^4\widehat\Psi_4$. Taking the outer value minus the
inner value at the same $R_c$ gives
\begin{align}
  \Delta\psi_0&=\Delta\widehat\Psi_0,\nonumber\\
  \Delta\partial_R\psi_0&=\Delta\partial_R\widehat\Psi_0,\nonumber\\
  \Delta\psi_4&=z_-^4\Delta\widehat\Psi_4.
\end{align}
The radial derivative in the spin-$-2$ equation also differentiates
the prefactor,
\begin{equation}
  \Delta\partial_R\psi_4
  =z_-^4\Delta\partial_R\widehat\Psi_4
  -4\ii a\cos\theta\,z_-^3\Delta\widehat\Psi_4.
\end{equation}

\section{Bianchi sources from the Weyl tensor}
\label{app:bianchi-sources}

\subsection{Weyl form of the Bianchi sources}

As discussed in the main text, the source terms in the Bianchi identities exhibit a cancellation between terms at leading order in $R$. 
Here we present an alternate formulation of computing these Bianchi sources that manifestly have faster decay rates without any cancellation and thus alleviate the amplification of numerical errors.

The strategy is to perturb the nonlinear vacuum equation satisfied by the Weyl tensor
\begin{equation}
 W_{abc}\equiv\nabla_d C_{abc}{}^d=0 .
 \label{eq:weyl-full-divergence}
\end{equation}
Here $\nabla$ and $C_{abc}{}^d$ are the connection and mixed Weyl
tensor of the full metric $g_{ab}$. We will obtain the sourced Bianchi identities for the reduced Weyl scalars as components of the above equation.

Denote their Kerr values by a ring and write
\begin{equation}
 \delta\nabla=\nabla-\mathring{\nabla},\qquad
 \delta C_{abc}{}^d=C_{abc}{}^d-\mathring C_{abc}{}^d .
\end{equation}
Since $\mathring{\nabla}_d\mathring C_{abc}{}^d=0$, the exact
equation becomes
\begin{equation}
 0=\mathring{\nabla}_d\delta C_{abc}{}^d
   +(\delta\nabla)_d\mathring C_{abc}{}^d
   +(\delta\nabla)_d\delta C_{abc}{}^d .
\end{equation}
The last term is already nonlinear in the metric. To isolate the linear parts of
the first two, we add an subtract their linearized functionals, denoted by a $(1)$ superscript. Subtracting
these variations defines the remainders
\begin{equation}
 C^{\mathrm{nl}}_{abc}{}^d=\delta C_{abc}{}^d-C^{(1)}_{abc}{}^d,\qquad
 (\delta\nabla)^{\mathrm{nl}}=\delta\nabla-(\delta\nabla)^{(1)} .
\end{equation}
These quantities only contain terms that are nonlinear in the metric.
The variation of $C_{abc}{}^d$ includes the variation of the metric
that raises its last index. Adding the linear
terms back gives a single equation valid at every order,
\begin{align}
 W^{(1)}_{abc}&=-W^{\mathrm{nl}}_{abc},\label{eq:reduced-weyl-divergence}\\
 W^{(1)}_{abc}&=\mathring{\nabla}_d C^{(1)}_{abc}{}^d
                  +(\delta\nabla)^{(1)}_d\mathring C_{abc}{}^d ,
                  \nonumber\\
 W^{\mathrm{nl}}_{abc}&=\mathring{\nabla}_d C^{\mathrm{nl}}_{abc}{}^d
           +(\delta\nabla)^{\mathrm{nl}}_d\mathring C_{abc}{}^d
           +(\delta\nabla)_d\delta C_{abc}{}^d .
 \label{eq:nonlinear-weyl-divergence}
\end{align}
For a parent product $Q$, Eq.~\eqref{eq:reduced-weyl-divergence} reads
\begin{equation}
 W^{(1)}_{abc}[h^Q]=-W^{\mathrm{nl},Q}_{abc}.
\end{equation}
Here $W^{\mathrm{nl},Q}_{abc}$ is the $Q$ component of the nonlinear
Weyl divergence. Since every term in
$W^{\mathrm{nl}}_{abc}$ is at least quadratic in the metric perturbation,
only lower-order metrics enter this source.

We use the numbering $(1,2,3,4)=(\ell,n,m,\bar m)$ for the Kerr tetrad.
In this appendix $S_i^Q$ denotes the source in the first-order
Bianchi equation for $\Psi_i^Q$. We write the Teukolsky sources of
Eq.~\eqref{eq:teukolsky-eq} explicitly as
$8\pi\mathcal S_{0,4}[T^{Q,\mathrm{eff}}]$.
In the outgoing light-cone gauge the $131$ and $133$ components of
Eq.~\eqref{eq:reduced-weyl-divergence} give
\begin{align}
 (\Th-4\rho)\Psi_1^Q &=(\eth'-\tau')\Psi_0^Q+S_1^Q,
 \nonumber\\
 S_1^Q&=W^{\mathrm{nl},Q}_{131},\\
 (\Th'-\rho')\Psi_0^Q &=(\eth-4\tau)\Psi_1^Q
                       +3\Psi_2^{(0)}\sigma^Q+S_0^Q,
 \nonumber\\
 S_0^Q&=-W^{\mathrm{nl},Q}_{133} .
 \label{eq:bianchi-ricci-sources}
\end{align}
The $134$ component similarly gives $S_2^Q=W^{\mathrm{nl},Q}_{134}$
in Eq.~\eqref{eq:psi2-bianchi-transport}.
To decouple $\Psi_0^Q$, apply $\Th-4\rho-\bar\rho$ to the
$\Psi_0^Q$ equation and add $\eth-4\tau-\bar\tau'$ applied to the
$\Psi_1^Q$ equation, with all field terms on the left.
The Kerr commutator eliminates $\Psi_1^Q$. The shear equation
$(\Th-\rho-\bar\rho)\sigma^Q=\Psi_0^Q$ supplies the
$-3\Psi_2^{(0)}$ term in $\mathcal O$. This gives
\begin{align}
 \mathcal O\Psi_0^Q
 &=8\pi\mathcal S_0[T^{Q,\mathrm{eff}}]\nonumber\\
 &=(\eth-4\tau-\bar\tau')S_1^Q
                +(\Th-4\rho-\bar\rho)S_0^Q .
 \label{eq:teukolsky-source-from-bianchi}
\end{align}

The primed equations in the ingoing light-cone gauge follow from
the $242$ and $244$ components,
\begin{equation}
 S_3^Q=W^{\mathrm{nl},Q}_{242},\qquad
 S_4^Q=-W^{\mathrm{nl},Q}_{244} .
 \label{eq:primed-bianchi-projections}
\end{equation}
In terms of the reduced curvature and the shear linear in $h^Q$,
the transport equations are
\begin{subequations}
\label{eq:all-conjugated-system}
\begin{align}
 (\Th'-4\rho')\Psi_3^Q &=(\eth-\tau)\Psi_4^Q+S_3^Q,
 \label{eq:all-conjugated-psi3}\\
 (\Th-\rho)\Psi_4^Q &=(\eth'-4\tau')\Psi_3^Q
                     +3\Psi_2^{(0)}\sigma'^Q+S_4^Q,
 \label{eq:all-conjugated-psi4}\\
 (\Th'-\rho'-\bar\rho')\sigma'^Q &=\Psi_4^Q .
 \label{eq:all-conjugated-shear}
\end{align}
\end{subequations}
The same elimination yields
\begin{align}
 \mathcal O'\Psi_4^Q
 &=8\pi\mathcal S_4[T^{Q,\mathrm{eff}}]\nonumber\\
 &=(\eth'-4\tau'-\bar\tau)S_3^Q
                +(\Th'-4\rho'-\bar\rho')S_4^Q .
 \label{eq:primed-teukolsky-bianchi-source}
\end{align}

The numerical advantage of the Weyl form appears at null infinity.
The two Ricci terms in the $\Psi_1^Q$ equation,
$(\Th-2\bar\rho)\Phi_{01}^Q$ and $(\eth-\bar\tau')\Phi_{00}^Q$,
are each $O(R^5)$. The $131$ Weyl projection exposes their
$O(R^6)$ difference before numerical evaluation. In particular, its
radial derivative acts on $C_{1213}=O(R^4)$ through $\Th-4\rho$.
For any regular coefficient $f$, the product rule gives
\begin{equation}
 (\Th-p\rho)(R^p f)
 =R^p\Th f+pR^{p-1}(\Th R-R\rho)f .
\end{equation}
On Kerr, $\Th R=-R^2+O(R^3)$ and $\rho=-R+O(R^2)$.
Thus $\Th R-R\rho=O(R^3)$, and $\Th f=O(R^2)$ by
Eq.~\eqref{eq:coordinate-ghp}. With $p=4$ both terms in the
factored derivative start at $R^6$. With $p=3$ the same argument
gives $R^5$ for the radial derivative of $-C_{1324}$ in $S_2^Q$.
We evaluate the small background traces in these projections using
$\mathring g^{bd}C_{abcd}=-(g^{bd}-\mathring g^{bd})C_{abcd}$,
which follows from $g^{bd}C_{abcd}=0$.
In Eq.~\eqref{eq:teukolsky-source-from-bianchi} the angular
derivative of $S_1^Q=O(R^6)$ starts at $R^7$. The radial operator
on $S_0^Q=O(R^5)$ removes its leading derivative in the same way,
since $4\rho+\bar\rho=5\rho+O(R^2)$. The resulting $R^7$ falloff
is therefore explicit in both terms of the Teukolsky source.

\section{Vanishing amplitude ratios for the negative channels}
\label{app:all-conjugated}

Consider a nonlinear mode $Q=\bar{q}_1\cdots\bar q_k$ where each mode $\bar{q}_i$ is a conjugated mode. At quadratic
order,  it was shown in~\cite{KheraMaYang2025} that the amplitude ratio $\ratio^Q_{\ell m_Q}$ for such modes vanished. Here, we show that this property is true for all orders.

Gauge invariance of the amplitude ratio in a fixed Bondi frame allows us
to work in the ingoing light-cone gauge throughout the proof. The metric
is asymptotically flat in this gauge, although the reconstruction equations
become ill-conditioned near null infinity.

We proceed by induction. Suppose that for every all-barred product $P$
through order $k$, the reduced $\Psi_4^P$ vanishes and the metric satisfies
\begin{equation}
 h^P_{an}=h^P_{a\bar m}=0 .
 \label{eq:negative-null-plane}
\end{equation}
We show that both properties hold at order $k+1$. The vanishing of
$\Psi_4$ then gives zero strain amplitude and hence zero amplitude ratio.
The first equality is the ingoing light-cone gauge condition. The second
follows from reconstruction. For a single barred parent,
$\Psi_4^{\bar q}=0$ by the choice of linear seed and all Ricci sources
vanish. The transport argument below therefore applies both to the
linear seed and to the nonlinear induction step.

Suppose Eq.~\eqref{eq:negative-null-plane} holds through order $k$, and
let $Q=\bar q_1\cdots\bar q_{k+1}$. To compute $\mathcal R^Q_{ab}$ in
Eq.~\eqref{eq:lower-order-ricci}, we need only the metric through order
$k$. We keep only its all-barred terms, since these alone can contribute
to the amplitude product $\bar A_{q_1}\cdots\bar A_{q_{k+1}}$.
By Eq.~\eqref{eq:negative-null-plane}, pairing either $n$ or $\bar m$
with any vector gives the same result in this metric as in Kerr.

The complex plane spanned by $n$ and $\bar m$ is totally null and is
preserved by Kerr parallel transport along itself, since $n$ is geodesic
and shear-free. For vector fields $X,Y$ in the plane, their Lie bracket
also lies in the plane. Every metric pairing in the Koszul formula for
$g(\nabla_XY,Z)$ therefore involves $X$, $Y$, or $[X,Y]$. It follows
that $\nabla_XY=\mathring\nabla_XY$ for the metric assembled through
order $k$. Applying this identity twice shows that curvature components
with three legs in the plane agree with Kerr. With four legs in the
plane the contraction vanishes by total nullity.

Now take the Ricci trace with two legs in this plane. The Kerr inverse
metric supplies a third leg in the plane, since it pairs $n$ with
$\ell$ and $\bar m$ with $m$. This part of the trace gives the Kerr
Ricci tensor, which vanishes. By Eq.~\eqref{eq:negative-null-plane},
the correction to the inverse metric has both legs in the plane, so
its contribution is a four-leg contraction and also vanishes. Taking
the $Q$ component gives
\begin{equation}
 \mathcal R^Q_{nn}=\mathcal R^Q_{n\bar m}
                  =\mathcal R^Q_{\bar m\bar m}=0 .
\end{equation}
Trace reversal preserves these three zero projections because the Kerr
metric vanishes on each pair. In particular, $\Phi_{22}^Q=\Phi_{21}^Q=0$.
The three projections are precisely those of the
effective stress-energy tensor entering $\mathcal S_4$ in
Eq.~\eqref{eq:S4-eqn}. The reduced Teukolsky equation is therefore
homogeneous. At a nonresonant product frequency, the ingoing horizon
and outgoing infinity conditions give $\Psi_4^Q=0$.

It remains to recover Eq.~\eqref{eq:negative-null-plane} at order
$k+1$. We use the transports along $n$ in Sec.~\ref{sec:ingoing-system}
with outgoing boundary conditions at infinity. At nonzero $\omega_Q$,
each homogeneous solution carries the advanced-time phase
$e^{-\ii\omega_Q v}$, since $v$ is constant along $n$. The outgoing
prescription excludes this solution, fixing each homogeneous
integration constant to zero. With $\Psi_4^Q=0$ and $\Phi_{22}^Q=0$,
the shear and expansion equations give $\sigma'^Q=\delta\rho'^Q=0$.
The two angular metric equations then read
\begin{align}
 (\Th'+\rho'-\bar\rho')h_{\bar m\bar m}^Q&=-2\sigma'^Q=0,\\
 (\Th'+\rho'-\bar\rho')h_{m\bar m}^Q&=-2\delta\rho'^Q=0 .
\end{align}
Thus both $h_{\bar m\bar m}^Q$ and $h_{m\bar m}^Q$ vanish.

The remaining component is $h_{\ell\bar m}^Q$. Since $\Psi_4^Q$,
$\Phi_{21}^Q$, and $\Phi_{22}^Q$ vanish, the primed Bianchi equation
gives $(\Th'-4\rho')\Psi_3^Q=0$ and hence $\Psi_3^Q=0$. The vanishing
angular metric components give $(\delta\tau'_{-})^Q=0$, so the mixed
transport reduces to $\Th'\delta\tau'^Q=0$ and gives $\delta\tau'^Q=0$.
Finally, $(\Th'-\bar\rho')h_{\ell\bar m}^Q=0$ gives $h_{\ell\bar m}^Q=0$.
Together with $h_{n\bar m}^Q=0$ by gauge, this accounts for every
component of $h_{a\bar m}^Q$. The reconstructed metric therefore obeys
Eq.~\eqref{eq:negative-null-plane} at the new order, closing the
induction.

In the asymptotically flat, outgoing representative the coefficient
of $R$ in the reduced $\Psi_4^Q$ determines the strain by
Eq.~\eqref{eq:psi4-amplitude}. Its vanishing gives
\begin{equation}
 \ratio^Q_{\ell m}=0 \qquad \text{for every }\ell .
 \label{eq:all-negative-ratio}
\end{equation}
Both the daughter strain and the parent strains in
Eq.~\eqref{eq:nonlinear-ratio} are waveform amplitudes in a fixed
Bondi frame, so extraction in that frame gives the same result in
any gauge.

\subsection{Numerical tests}

\begin{figure}[tbp]
 \centering
 \includegraphics[width=\linewidth]{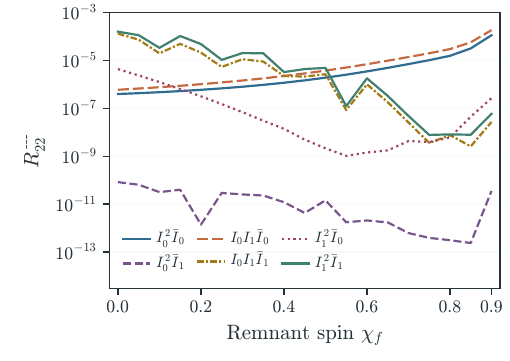}
 \caption{Dimensionless magnitude $M_f^2|\ratio_{22}^{\text{-}\text{-}\text{-}}|$ of the
 cubic strain ratio in the all-conjugated channel. For each parent family
 $I_i I_j\bar I_k$ in the legend,
 $\ratio_{22}^{\text{-}\text{-}\text{-}}=\ratio_{22}^{Q^-_{ijk}}$. We use
 $(N,N_\theta)=(32,24)$ and MF2 arithmetic throughout the sweep
 from $\chi_f=0$ to $0.90$ in steps of $0.05$. The largest magnitude
 across all six families and spins is $1.9\times10^{-4}$.}
 \label{fig:all-negative-spin}
\end{figure}

Figure~\ref{fig:all-negative-spin} tests Eq.~\eqref{eq:all-negative-ratio}
for the six $m_Q=2$ cubic families of Sec.~\ref{sec:cubic}. In the
frequency family of $I_i I_j\bar I_k$, the $(-,-,-)$ product is
$Q^-_{ijk}=\overline{I_i^\star}\,\overline{I_j^\star}\,\bar I_k$.
Since its strain ratio vanishes exactly, the computed magnitude
directly measures the absolute numerical error. At fixed resolution
the $I_0^2\bar I_1$ family has the smallest residual at every spin.

\section{Transition-point robustness and supplementary numerical checks}
\label{app:robustness}

The interface test probes the outgoing strain at infinity. Angular
refinement also probes the reconstructed metric close to the horizon.

\begin{figure*}[t]
 \centering
 \includegraphics[width=\linewidth]{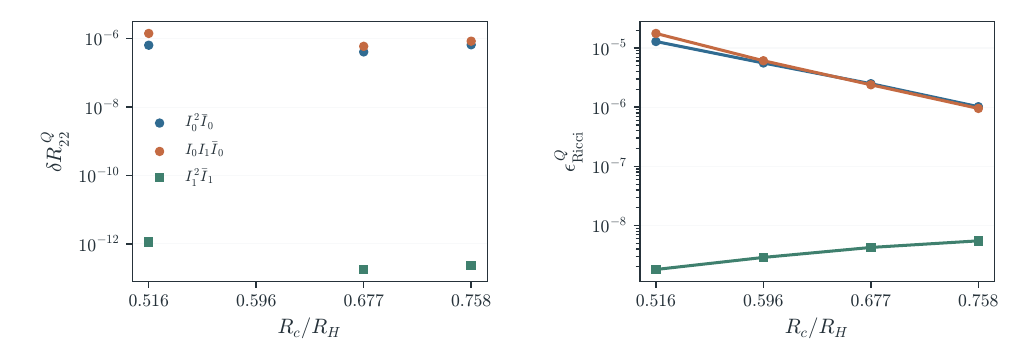}
 \caption{Effect of varying the gauge interface at $\chi_f=0.7$ on
 the $(+,+,-)$ coupling (left) and the full-contour Ricci residual
 $\epsilon_{\mathrm{Ricci}}^Q$ (right). For each product,
 $\delta\ratio^Q_{22}$ compares the complex coupling
 with its value at $R_c^\star/R_H\simeq0.596$ on the same
 $(N,N_\theta)=(64,24)$ mesh. The reference point has zero change
 and is omitted on the left. Over $0.516\leq R_c/R_H\leq0.758$,
 the largest fractional change is $1.4\times10^{-6}$.}
 \label{fig:transition-robustness}
\end{figure*}

To isolate the effect of the gauge interface, we move it among
existing boundaries of the real radial mesh while holding the grid,
contour, and arithmetic precision fixed. We use
Eq.~\eqref{eq:ratio-convergence} with
$\ratio^Q_{\mathrm{ref},\ell m}=\ratio^Q_{\ell m}(R_c^\star)$.
For all three families the outgoing $(2,2)$ coupling changes little
as the interface moves (Fig.~\ref{fig:transition-robustness}).


\begin{figure*}[t]
 \centering
 \includegraphics[width=\linewidth]{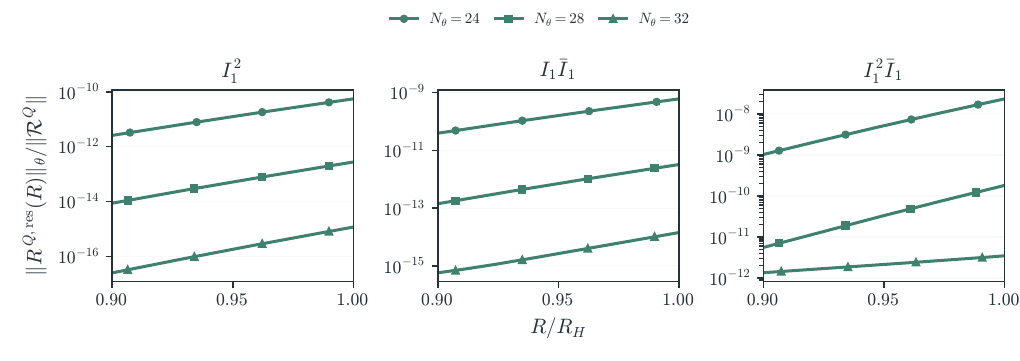}
 \caption{Near-horizon residual profiles for the quadratic products
 $I_1^2$ and $I_1\bar I_1$ and the cubic product they drive,
 $I_1^2\bar I_1$, at $\chi_f=0.7$.
 We vary $N_\theta$ at fixed $N=64$, normalizing each profile by its
 source norm over the full contour. At $R=R_H$, the cubic product has
 the largest relative angular norm at each resolution, reaching
 $2.3\times10^{-8}$, $1.8\times10^{-10}$, and $3.5\times10^{-12}$
 for $N_\theta=24$, $28$, and $32$, respectively.}
 \label{fig:near-horizon-angular-resolution}
\end{figure*}

Angular refinement tests the reconstruction both before and after
the cubic source is formed. For $I_1^2\bar I_1$, the near-horizon
Ricci residual decreases with increasing $N_\theta$ at fixed radial
resolution, both for the intermediate second-order metric and for the
resulting third-order reconstruction
(Fig.~\ref{fig:near-horizon-angular-resolution}).


\section{Nonlinear modes on the negative imaginary axis}
\label{app:source-pole}

For a fixed product $Q$, at nonlinear order we are solving for the particular retarded solution of the
Teukolsky equation proportional to $e^{-\ii\omega_Q t}$. For one separated mode $(s,\ell,m_Q)$, let $G(\omega;r,r')$
denote the retarded radial Green's function. And let $S_Q(r')$ be the projected nonlinear source which has noncompact support.

We can solve this using the one-sided Laplace transform of the source, which has a simple pole at $\omega_Q$,
\begin{equation}
 \int_0^\infty\!\dd t\,e^{\ii\omega t}
 S_Q(r')e^{-\ii\omega_Qt}=\frac{\ii S_Q(r')}{\omega-\omega_Q}.
\end{equation}
Consider now the problem with zero initial data at $t=0$. While this is not the particular solution we are looking for, it differs from the particular
solution only by retarded homogeneous solutions. Both solve the same sourced equation for
$t>0$, so their difference is a homogeneous solution. Since both satisfy retarded boundary conditions, their difference does as well. Thus, these homogeneous solutions
account for the difference in the initial data from the desired particular solution. The full retarded
solution for this initial data is given by the convolution
\begin{equation}
 \int_{r_+}^\infty\!\dd r'\,S_Q(r')
 \int_\Gamma\!\frac{\dd\omega}{2\pi}\,
 \frac{\ii e^{-\ii\omega t}G(\omega;r,r')}{\omega-\omega_Q},
 \label{eq:driven-retarded-integral}
\end{equation}
where $r_+$ is the outer horizon radius and $\Gamma$ runs from left to
right above the real $\omega$ axis. We identify the driven term in the
frequency integral at fixed $r$ and $r'$. If
$\operatorname{Re}\omega_Q\ne0$ and $G$ is analytic at $\omega_Q$,
deforming $\Gamma$ into the lower half-plane isolates the source pole.
Its residue gives the particular solution
\begin{equation}
 e^{-\ii\omega_Qt}\int_{r_+}^\infty\!\dd r'\,
 G(\omega_Q;r,r')S_Q(r').
\end{equation}
Here and below, the radial integral at the driven frequency uses the
outgoing contour prescription of Sec.~\ref{sec:outgoing-prescription}.
Poles of $G$ at linear QNM frequencies give homogeneous ringdown
excited by the same source, but are not part of the particular solution we would like.

Now suppose $\omega_Q$ lies on the negative imaginary axis. This occurs
for example for $Q=q\bar q$, for which $\omega_Q=2\ii\operatorname{Im}\omega_q$.
The source pole then lies on the radial branch cut down the negative
imaginary $\omega$ axis. Denote the right and left limits of the Green's
function on the cut by
\begin{equation}
 G_{\rm R,L}(\omega)=\lim_{\epsilon\downarrow0}
 G(\omega\pm\epsilon;r,r'),
 \label{eq:driven-green-banks}
\end{equation}
with the upper sign on the right bank. The two limits are obtained by
continuing the outgoing boundary condition from opposite sides of the cut.
We assume that both limits are regular at $\omega_Q$ and that the
source pole has the same residue on both banks. The deformed contour runs down the right side of the cut and up the
left. On each side it skirts $\omega_Q$ on a clockwise semicircle.
The factor $\ii\,\dd\omega/[2\pi(\omega-\omega_Q)]$ integrates to
$1/2$ on each semicircle. Writing $\Delta G=G_{\rm R}-G_{\rm L}$,
the cut contribution to the frequency integral in
Eq.~\eqref{eq:driven-retarded-integral} is therefore
\begin{equation}
 \begin{aligned}
 &\operatorname{PV}\!\int_0^{-\ii\infty}\frac{\ii\,\dd\omega}{2\pi}\,
   \frac{e^{-\ii\omega t}\Delta G(\omega)}{\omega-\omega_Q}\\
 &\quad+e^{-\ii\omega_Qt}\,
   \frac{G_{\rm R}(\omega_Q)+G_{\rm L}(\omega_Q)}{2}.
 \end{aligned}
 \label{eq:driven-cut-density}
\end{equation}

The two terms in Eq.~\eqref{eq:driven-cut-density} play different
roles in the field equation. Let $\mathcal D_\omega$ denote the radial
Teukolsky operator normalized so that
$\mathcal D_\omega G(\omega;r,r')=\delta(r-r')$. At each ordinary point
of the radial cut, both sides of the branch cut have the same operator and the same point
source. Subtracting and adding their equations gives
\begin{align}
 \mathcal D_\omega\,\Delta G(\omega)&=0,\nonumber\\
 \mathcal D_\omega\,
 \frac{G_{\rm R}(\omega)+G_{\rm L}(\omega)}{2}
 &=\delta(r-r').
 \label{eq:driven-cut-equations}
\end{align}
Thus the principal-value integral superposes homogeneous solutions,
each with its own time dependence $e^{-\ii\omega t}$. The second term in
Eq.~\eqref{eq:driven-cut-density} selects $\omega_Q$ and supplies the full
source at that frequency. Because we are looking for a particular solution
at the driven frequency $\omega_Q$, it is the average term which provides
the retarded particular solution. The principal-value integral contributes
to the homogeneous field that accounts for the difference in initial data.
Thus, the prescription for source terms on the imaginary axis is to average the limits of the Green's function from the left
and right of the branch cut. On the complex contours considered in the main text, this corresponds to averaging the solutions
obtained by imposing the outgoing boundary condition on each contour in turn.

\bibliography{references}

\end{document}